\documentclass[preprint,3p]{elsarticle}
\journal{PREPRINT}
\usepackage{graphicx}           
\usepackage{amssymb,amsmath}
\usepackage{xspace}
\usepackage{color}
\usepackage{longtable}
\usepackage{enumitem}
\usepackage{hyperref}
\usepackage{algorithm}
\usepackage{algpseudocode}
\usepackage{caption}
\usepackage{subcaption}
\usepackage{comment}
\graphicspath{{figures/}}
\newcommand{\nc}{\newcommand}
\nc{\rnc}{\renewcommand}
\nc{\bs}{\boldsymbol}
\nc{\mrm}{\mathrm}
\rnc{\matrix}[2]{\left[\!\!\begin{array}{#1}
	#2\end{array}\!\!\right]}
\rnc{\vector}[1]{\matrix{c}{#1}}
\nc{\mm}[1]{\boldsymbol{#1}}
\nc{\mms}[1]{\boldsymbol{#1}}
\nc{\real}[1]{\Re\left\{ #1 \right\}}
\nc{\imag}[1]{\Im\left\{ #1 \right\}}
\nc{\dd}{\mathrm{d}}
\nc{\ii}{\mathrm{i}}
\nc{\ee}{\mathrm{e}}
\nc{\inv}{^{-1}} 
\nc{\herm}{^{\mathrm H}}
\nc{\tra}{^{\mathrm T}}
\nc{\conj}[1]{ \overline{#1} }
\nc{\normal}{\mathrm n}
\nc{\tangential}{\mathrm t}
\nc{\kn}{{k_{\normal}}}
\nc{\kt}{{k_{\tangential}}}
\nc{\red}[1]{\textcolor{red}{#1}}
\nc{\green}[1]{\textcolor{green}{#1}}
\nc{\COMMENT}[1]{\textcolor{red}{#1}}
\nc{\ie}{i.\,e.\xspace}
\nc{\eg}{e.\,g.\xspace}
\nc{\vs}{vs.\xspace}
\nc{\cf}{cf.\,\xspace}
\nc{\myquote}[1]{`#1'}
\nc{\etal}{et al.\xspace}
\nc{\etc}{etc.\xspace}
\nc{\fabstand}{\,}
\nc{\fp}{\fabstand.}
\nc{\fk}{\fabstand,}
\nc{\tab}[5][tbh]{\begin{table}[#1]\centering\caption{#4\label{tab:#5}}\begin{tabular}{#2}\hline #3 \\ \hline\end{tabular}\end{table}}
\nc{\ns}{N_\text{s}}
\nc{\fig}[4][tbh]{
\begin{figure}[#1]
\centering
\includegraphics[width=#4\textwidth]{figures/#2}
\caption{#3\label{fig:#2}}
\end{figure}}
\nc{\e}[2]{\begin{equation} #1 \label {eq:#2} \end{equation}}
\nc{\est}[1]{\begin{equation*} #1 \end{equation*}}
\nc{\ea}[1]{
\begin{eqnarray}
#1 \end{eqnarray}}
\nc{\east}[1]{
\begin{eqnarray*}
#1 \end{eqnarray*}}
\nc{\fref}[1]{{Fig.~\ref{fig:#1}}}
\nc{\frefo}[1]{{\ref{fig:#1}}}
\nc{\frefs}[1]{{Figs.~\ref{fig:#1}}}
\nc{\tref}[1]{{Tab.~\ref{tab:#1}}}
\nc{\trefo}[1]{{\ref{tab:#1}}}
\nc{\trefs}[1]{{Tab.~\ref{tab:#1}}}
\nc{\eref}[1]{{Eq.~(\ref{eq:#1})}}
\nc{\erefo}[1]{(\ref{eq:#1})}
\nc{\erefs}[1]{{Eqs.~(\ref{eq:#1})}}
\nc{\sref}[1]{{Section~\ref{sec:#1}}}
\nc{\srefo}[1]{\ref{sec:#1}}
\nc{\srefs}[1]{{Sections~\ref{sec:#1}}}
\nc{\ssref}[1]{{Section~\ref{sec:#1}}}
\nc{\ssrefo}[1]{\ref{sec:#1}}
\nc{\ssrefs}[1]{{Sections~\ref{sec:#1}}}
\nc{\aref}[1]{{{\ref{sec:#1}}}}
\nc{\arefo}[1]{{\ref{sec:#1}}}
\nc{\arefs}[1]{{{\ref{sec:#1}}}}
\nc{\MOD}[1]{\textcolor{blue}{#1}}
\nc{\kbb}{\mm k_{\mrm{bb}}}
\nc{\kbbinv}{\mm k_{\mrm{bb}}^{-1}}
\nc{\kbi}{\mm k_{\mrm{bi}}}
\nc{\kib}{\mm k_{\mrm{bi}}^{\mrm{T}}}
\nc{\kii}{\mm k_{\mrm{ii}}}
\nc{\dii}{\mm d_{\mrm{ii}}}
\nc{\mii}{\mm m_{\mrm{ii}}}
\nc{\mbb}{\mm m_{\mrm{bb}}}
\nc{\db}{\mm d_{\mrm{b}}}
\nc{\vb}{\mm v_{\mrm{b}}}
\nc{\ai}{\mm a_{\mrm{i}}}
\nc{\vi}{\mm v_{\mrm{i}}}
\nc{\di}{\mm d_{\mrm{i}}}
\nc{\dvi}{\dot{\mm v}_{\mrm{i}}}
\nc{\ddi}{\dot{\mm d}_{\mrm{i}}}
\nc{\fexFE}{\mm f_{\mrm{FE,ex}}}
\nc{\fexb}{\mm f_{\mrm{ex,b}}}
\nc{\fexi}{\mm f_{\mrm{ex,i}}}
\nc{\wb}{\mm W_{\mrm{b}}}
\nc{\wbtra}{\mm W_{\mrm{b}}^{\mrm T}}
\nc{\g}{\mm g}
\nc{\h}{\mm h}
\nc{\gam}{\mm \gamma}
\nc{\lam}{\mm \lambda}
\nc{\gamk}{\gam}
\nc{\lamk}{\lam}
\nc{\gimp}{{\g}_{\mrm{imp}}}
\nc{\gamimp}{{\gam}_{\mrm{imp}}}
\nc{\dgimp}{\dot{\g}_{\mrm{imp}}}
\nc{\C}{\mm C}
\nc{\nC}{n_{\mrm{C}}}
\nc{\dt}{\Delta t}
\nc{\dg}{\Delta \g}
\nc{\proj}{\operatorname{proj}}
\nc{\projC}[1]{{\operatorname{proj}}_{\mathcal C}\left(#1\right)}
\nc{\qmod}{q_{\mrm{mod}}}
\nc{\Dmod}{\zeta}
\nc{\nmod}{M}
\nc{\nmodEL}{N}
\nc{\epsAL}{{\mm\varepsilon}_{\mrm{AL}}}
\nc{\epsALtil}{\tilde{\mm\varepsilon}_{\mrm{AL}}}
\nc{\NLstep}{{\sf{NLstep}}\xspace}
\nc{\NLvib}{{\sf{NLvib}}\xspace}
\nc{\MATLAB}{{\sf{MATLAB}}\xspace}
\nc{\true}{{\sf{true}}}
\makeindex             

\begin{document}

\begin{frontmatter}

\title{NLstep - an Open Source tool for simulating structural dynamic contact problems}

\author{Malte Krack$^1$, Johann Gross$^2$}
\address{$^1$ Corresponding author. Email: malte.krack@ids.uni-hannover.de. Postal Address: Leibniz University Hannover, Institute of Dynamics and Vibration Research, An der Universität 1, 30823 Garbsen, GERMANY\\
$^2$ NoVibTech GmbH, GERMANY}

\begin{abstract}
We present NLstep, a MATLAB tool for time step integration specifically designed for structural dynamic problems involving contact.
A preceding nonlinear static analysis may be carried out with a conventional FE tool.
Stiffness and mass matrices are then derived which describe the linear behavior around the obtained static equilibrium.
These serve as point of departure for the dynamic analysis in NLstep.
Dedicated component mode synthesis methods are then applied for two reasons.
First, the model order is reduced by truncating the dynamics to typically only a few tens of the most relevant normal modes, with negligible loss of accuracy.
Second, a mass matrix with zero partitions associated with the contact is obtained aiming to mitigate errors related to artificial oscillations.
The simulation method combines an explicit stepping of the linear internal dynamics with an implicit solution of the quasi-static contact problem using an augmented Lagrangian approach.
Important benefits of the proposed method are that neither a restitution coefficient nor a penalty parameter has to be specified, and relatively large time steps are possible independent of the FE mesh.
Numerical examples, ranging from the well-known 1D bouncing bar to application-oriented 3D FE models with spatially resolved frictional contact, demonstrate the high robustness and efficiency of the tool, as well as the excellent energy conservation and long-term behavior.
So far, the tool is restricted to linear behavior aside from contact, but extensions towards large rigid body rotations and geometrically nonlinear behavior are planned.
\end{abstract}


\end{frontmatter}

\section{Introduction\label{sec:intro}}
Contact is one of the last open challenges in dynamics.
Remarkably, the mathematical models for contact, which we use today, are some hundreds years old.
Still, we struggle with the construction of robust computational methods, especially in the dynamic case.
Contact in dynamics is a wide area involving different problem classes.
This includes, in particular, the dynamics of particles commonly simulated using the Discrete Element Method, the dynamics of machines and mechanisms commonly simulated using the methods of rigid and flexible multi-body dynamics, and structures or devices undergoing collisions as commonly simulated using explicit FE analysis.
The problem class addressed in this work is
\begin{itemize}
    \item a system of flexible bodies, which
    \item undergoes small displacements around a given static equilibrium,
    \item for which contact without or with friction play an important role, and
    \item the long-term dynamic behavior is of interest.
\end{itemize}
Contact may occur at mechanical connections between the bodies or with rigid obstacles, and may take various forms, \eg, interlocked or press-fit, including bolted or riveted joints, or initially open interfaces that may close under dynamic loads.
Small displacements implies linear behavior except for contact.
Long-term means that the simulated time spans many periods of the lowest-frequency elastic modes, which typically dominate the long-term dynamics.
In addition, wave propagation due to recurrent contact events might be important. 
With this, both vibrations and acoustics, and, of course, contact play a central role in the described problem class.
Henceforth, we briefly refer to this as \emph{structural dynamic contact problems}.
This problem class is quite different from the aforementioned ones (particles; classical multi-body dynamics; short-term simulation of shock-type events), and we feel that it so far received little attention in the community of this journal.
This work introduces a publicly available simulation tool, called \NLstep, specifically designed for structural dynamic contact problems.
In the following, we explain the engineering relevance of this problem class, and, with this, highlight the prospective range of utility of \NLstep.
Subsequently, we explain why the state-of-the-art methods and tools, especially in explicit/implicit FE analysis and multi-body dynamics, are not well-suited for structural dynamic contact problems.
We then present the outline of the remaining article.

\subsection{Prospective range of utility and its engineering relevance\label{sec:engineeringRelevance}}
In many structural dynamic problems, contact plays a central role.
In the following, we focus on three categories of technical examples:
friction damping, nonlinear dynamics triggered by contact without or with friction, and vibro-impact phenomena.
\\
Damping is of utmost engineering relevance, in particular, in the realm of what is denoted noise, vibration and harshness.
Damping determines how large vibrations become in the resonant case, how quickly vibrations ring down after shock-type loads, how strongly and colored a system responds to broadband excitation.
Also, the sign of the damping and its evolution with the vibration level determine whether self-excited (\eg flutter) vibrations appear and whether they can be survived.
In the absence of specific mitigation devices, damping is very light, with damping ratios of relevant modes of typically $\ll 1\%$, often $<0.1\%$.
This is especially so for modern, high-efficiency and lightweight structures and systems.
Damping is then usually dominated by \emph{dry frictional dissipation} at mechanical connections \cite{Gaul.1999,Brake.2018}.
In fact, friction dampers are deliberately introduced for passive vibration mitigation.
Without friction damping, the blades of modern gas and steam turbines, for instance, would not survive resonances \cite{srin1997,popp2003a}. 
Even without friction and without local dissipation (\eg plasticity) in the contact region, impacts tend to transfer a substantial amount of energy to a large number of modes.
When energy is scattered to high-frequency modes, the dissipation takes place on faster time scales, which increases the effective damping.
This concept has been demonstrated to be useful for vibration and shock mitigation \cite{Tempelman.2022,Chabrier.2022,Theurich.2023}.
\fig[h]{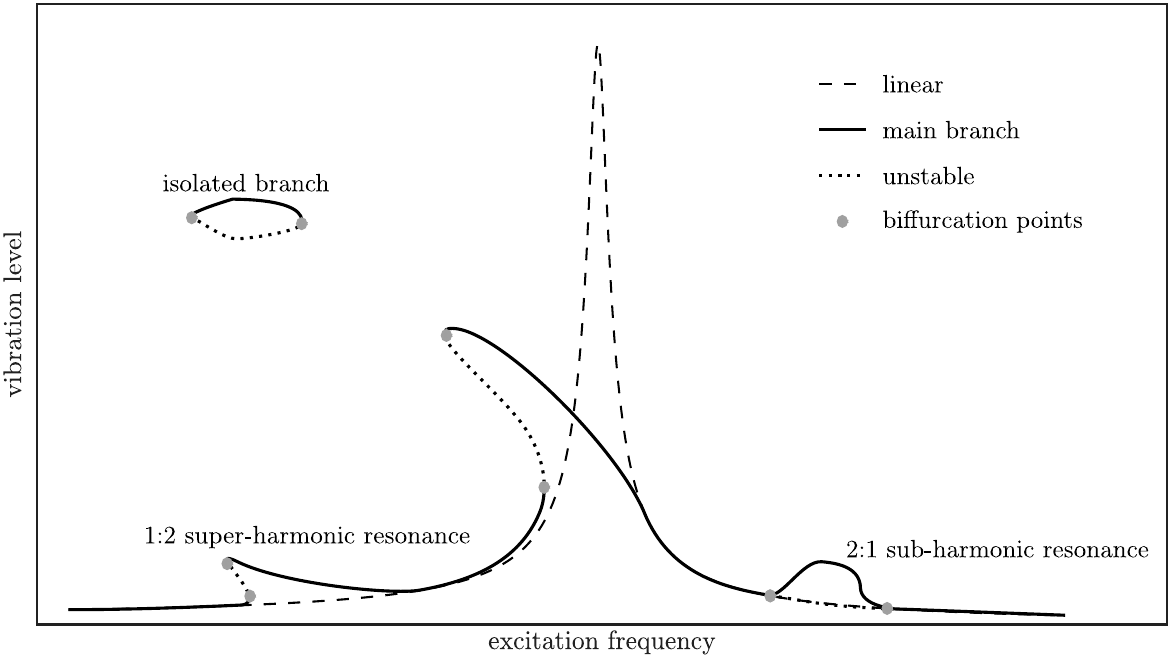}{Schematic of a frequency response diagram indicating common nonlinear dynamic phenomena.}{0.8}
\\
In the presence of vibrations, initially separated interfaces may undergo recurrent closing-opening events, and likewise, initially locked interfaces may undergo recurrent opening-closing events.
This changes the effective stiffness, provided by a contact interface, with the vibration level.
This leads to a \emph{nonlinear dynamic phenomena}.
In particular, resonance peaks \myquote{bend over}, giving rise to multiple equally possible long-term vibration states \cite{nayf1979}.
This is schematically illustrated in \fref{frf_sketch}, and is sometimes referred to as bi-/multi-stability or Duffing-type behavior.
Some of the vibration states may be at high-level and occur on isolated branches; \ie, they are disconnected from the response branches that extend to the quasi-linear behavior, so that they are easily overlooked in the analysis, which makes them particularly dangerous.
In addition, the discontinuous and nonlinear character of opening-closing contact generates higher harmonics, which may each engage into resonance phenomena that have no counterpart in the linear world \cite{noel2014}.
Examples are secondary external resonance phenomena such as the super- (1:2) and sub-harmonic (2:1) response peaks indicated in \fref{frf_sketch}.
The sudden transitions between open and closed contact also creates vibration signatures that can be useful for detecting defects, \eg, a loosening bolt \cite{Aldana.2022} or a crack within a critical component \cite{Yang.2018}.
\\
In numerous applications, stationary and moving flexible parts undergo repeated opening-closing events, without or with important friction effects.
This is responsible for a wide range of vibration and acoustic phenomena.
For instance, miniature acceleration sensors and gyroscopes (Microelectromechanical systems; MEMS) rely on an elastically suspended mass, which may come into contact with its casing under excessive loads as in the case of an accidental drop \cite{Ghisi.2009}.
The subsequent dynamics determines the survival and proper further functioning of these sensitive devices.
Other examples of essentially the same situation are found in rotor dynamics \cite{Sinou.2009}, and in aircraft engines where the blades may undergo rub-impacts with the casing under certain loads \cite{Batailly.2012}.
Some devices, products and machines actually rely on recurrent impacts.
An example is atomic force microscopes, where a (resonantly-driven) cantilever undergoes intermittent contact with the sample surface. 
Other examples are found in process engineering, \eg, ultrasonic machining \cite{Nath.2008}, or percussive drilling \cite{Wiercigroch.2005}.
Both (stick-slip) friction and (opening-closing) unilateral interaction are responsible for a large part of unwanted noise, namely in the form of squeak and rattle, respectively \cite{Qatu.2009}.

\subsection{Computational challenges and methodological deficiencies\label{sec:challenges}}
All above engineering examples are at the core structural dynamic (vibration and/or acoustic) problems where contact (without or with friction) plays a central role, damping is very light and the long-term behavior is of primary interest.
Hence, inertial loads cannot be neglected so that the problem cannot be idealized to a quasi-static one.
Also, the problems are very different from those commonly analyzed via the tools and methods from multi-body dynamics, where large displacements and rotations are often crucial and damping (of various physical origin) is usually high to ensure sufficiently calm and smooth (non-oscillatory) motion. 
Finally, the described problems are very different from those commonly simulated via explicit FE analysis, such as collision and seismic events, where instantaneous dissipation occurs in the form of plasticity, and the simulated time is usually short compared to the period of the lowest-frequency elastic modes.
\\
An important challenge of structural dynamic contact problems is that they involve a wide range of time and length scales.
To properly describe the interaction between contact and structural dynamics, a relatively fine spatial resolution is needed when compared to the dimensions of the flexible bodies.
This applies to both, the contact region and other regions of dynamic stress concentration.
Also, a relatively fine temporal resolution is needed to properly capture the individual contact phases (open; sticking; sliding), and these may be highly non-uniform within a given contact interface.
In particular, the required time step is short compared to the period of the relevant low-frequency vibration modes.
And many of such periods must be simulated to determine the long-term behavior, since the transients die out only slowly under the given light damping, and the long-term behavior must be computed for numerous combinations of excitation and design parameters to assess vibration safety and acoustic performance.
\\
%
\fig[htb]{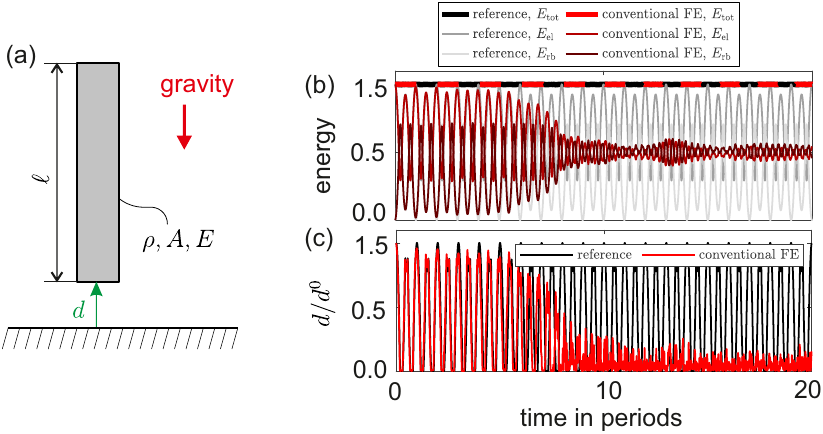}{Bouncing bar benchmark: (a) setup, (b) and (d) results obtained with conventional FE simulation vs.~exact solution (reference). $E_{\mrm{tot}}$, $E_{\mrm{el}}$ and $E_{\mrm{rb}}$ stand for total, elastic and rigid-body energy. These energies contain both kinetic and potential contributions.}{.9}
%
The deficiency of conventional FE simulations for structural dynamic contact problems can be illustrated with the well-known \emph{bouncing bar} benchmark (\fref{bar_setup_extended}).
Here, an elastic bar drops from a certain height $d^0$ onto the rigid ground.
An exact solution (\emph{reference}) is known for the continuous case, which describes the different phases in a piece-wise way (free flight as rigid body; finite-duration contact with propagating wave; free flight with propagating wave).
For the considered parameters, the bar bounces periodically (\fref{bar_setup_extended}c).
According to conventional FE simulation, however, the bar practically does not lift off anymore after a few bounces.
Conventional FE models associate a finite mass with each node, including those at the contact interface (here the lower end of the bar).
To obtain a well-posed problem, an impact law, \ie, a relation between relative velocities before and after the collision, must be specified.
Here, we used a Newton-type impact law with a restitution coefficient of unity, aiming to avoid a non-physical energy loss, but we remark that any reasonable impact law imposes a sudden change of relative velocities (velocity jump).
Consequently, each impact is associated with a finite impulse (velocity jump of a finite mass), which tends to generate high-frequency oscillations.
Those are artificial in the sense that they do not occur in the continuous reference.
After a while, almost all energy has been transferred to high-frequency elastic vibration modes, so that almost no energy is left for free flight phases.
Remarkably, the initial energy is conserved well with the selected time integration scheme (\fref{bar_setup_extended}b).
This demonstrates the limitation of aiming just for the conservation of energy, linear and angular momentum, as commonly done in computational (contact) mechanics \cite{Laursen.2002,Love.2003}:
Those criteria ignore the non-physical redistribution of mechanical energy, as observed here, which have a crucial influence on the long-term behavior.
Besides distorting the structural dynamics, the artificial high-frequency oscillations require a high computation effort (tiny time steps required; many iterations needed for implicit schemes).
\\
To mitigate the artificial oscillations, it is commonly proposed to introduce numerical damping \cite{Solberg.1998,Doyen.2011}, or algorithmic damping.
A simple form of algorithmic damping is to set the relative velocity after the impact to zero.
More sophisticated schemes aim to dissipate specifically the artificial inertia terms \cite{Deuflhard.2008}, or achieve a contact stabilization by constraint enforcement on both position and velocity level \cite{Bruls.2014,Acary.2013,Cosimo.2020}.
Recall that very light physical damping is typical for the target problem class of structural dynamic contact problems.
Here, non-physical numerical/algorithmic damping may distort the long-term behavior in a different, but not less critical way than the aforementioned artificial high-frequency oscillations.
In other words, the artificial oscillations are of much less concern if there is moderate or even high physical damping \cite{Schindler.2015}.
Both numerical/algorithmic damping, and the artificial transfer of energy to high frequencies tend to increase the apparent damping of the relevant (low-frequency) vibration modes, which may lead to a dangerous under-prediction of the response level.
It is important to emphasize that the described dilemma is not restricted to the rigid enforcement of contact constraints, but it occurs also in the case of reasonably steep (\eg penalty) regularization \cite{Tschigg.2018,Doyen.2011}, as shown also in \ssref{bouncingBar}.
\\
Renard \etal \cite{Khenous.2008} pioneered the massless-boundary concept, also called mass redistribution or singular dynamic method.
The idea is to derive a semi-discrete problem formulation that associates zero partitions of the mass matrix to the nodal degrees of freedom involved in the contact enforcement.
With such a \emph{massless-boundary model}, artificial oscillations are mitigated even without numerical/algorithmic damping.
To achieve such a singular mass matrix, one can use a modified element quadrature \cite{Hager.2008}, use modified shape functions \cite{Dabaghi.2019}, or use mixed-field variational approaches \cite{Renard.2010,Tkachuk.2013}.
In our view, this approach tackles the problem closer to its cause, and this inspired the computational approach implemented in \NLstep.
Further, our approach exploits linear behavior aside from contact.
Specifically, this facilitates obtaining a massless-boundary model via component mode synthesis, without significant loss of accuracy.
This also permits a simplified contact modeling.
We propose an event-capturing time integration and use the leapfrog scheme.
Effectively, this permits to split the algorithm into a quasi-static step, where the contact problem is implicitly and robustly solved via an augmented Lagrangian approach, and an explicit modal-dynamics-type step for the internal dynamics.

\subsection{Outline of remaining article\label{sec:outline}}
An overview of the \NLstep tool is given in \sref{overview}, including provided examples and requirements.
A user guide is given in \aref{userGuide}.
The computational methodology is described in \sref{comp}.
Selected numerical examples are shown in \sref{numExamples}.
This article ends with concluding remarks in \sref{conclusions}.

\section{Overview of the tool and how to use it\label{sec:overview}}
\NLstep is available via \url{https://github.com/maltekrack/NLstep} with a GNU license (GPL-3.0).
\NLstep is a \MATLAB tool for time step integration specifically designed for structural dynamic problems involving contact.
An FE model obtained with a conventional FE tool can be used as point of departure.
The tool permits to simulate the system's response starting from a given set of initial conditions under possible forcing, imposed contact gap and velocity at the contacts, each of which may have an arbitrary explicit time dependence.
\\
\NLstep was developed by the authors of this manuscript.
We appreciate that there are sophisticated open source tools for particle dynamics, and for flexible multi-body dynamics.
Also, there are conventional tools for implicit and explicit FE analysis.
But none of those is suitable for the defined class of structural dynamic contact problems, for the reasons explained above.
In particular, we are not aware of an open source or even a commercial tool which implements the singular mass matrix method.
\\
Besides the general lack of a time step integration tool for structural dynamic contact problems, an important motivation for developing \NLstep was to overcome the limitations of Harmonic Balance \cite{Krack.2019}.
In particular, \NLstep permits to study transient dynamics as well as non-periodic steady state dynamics (\eg deterministic chaos).
\NLstep is a competitive alternative to Harmonic Balance even in the periodic case, especially for sharply or non-regularized contact, where the transitions (stick/slip; opening/closing) lead to slow harmonic convergence.

\subsection{Included examples\label{sec:includedExamples}}
The examples (located in the folder \myquote{EXAMPLES}) shall illustrate the typical usage described above.
A schematic overview of the currently included examples\footnote{Status 2026. More examples might be added in the future.}
is given in \fref{NLstep_examples}, and a brief description follows:
\fig[htb]{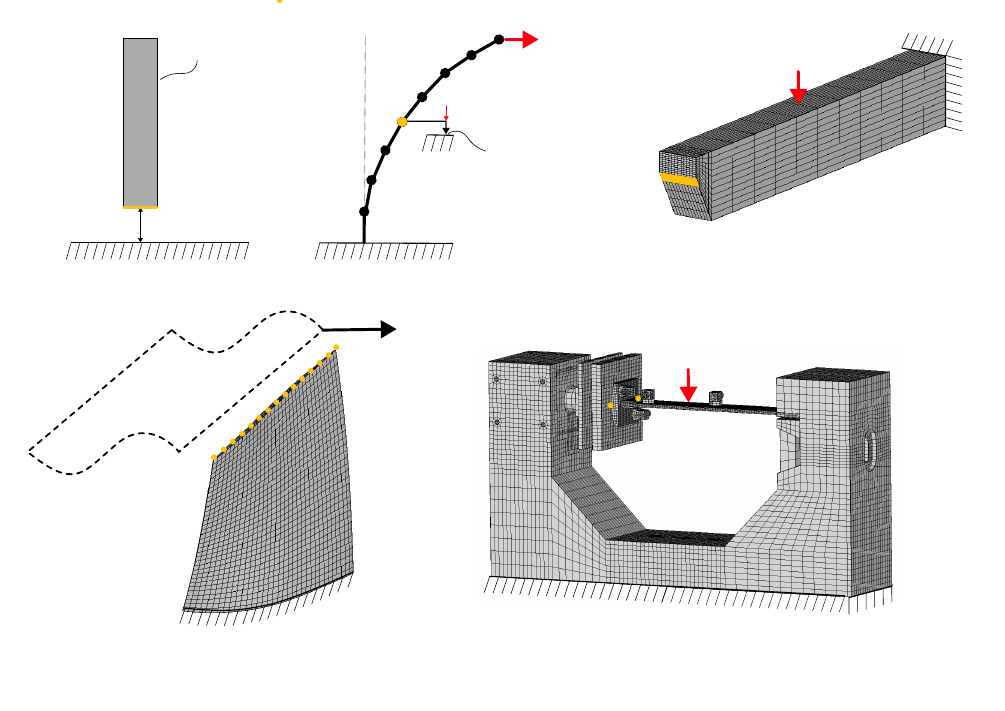}{Schematic overview of NLstep examples. Contact locations are highlighted in orange.}{1.0}

\paragraph{\myquote{01\_bouncingBar}} common bouncing bar problem with exact reference; features a 1D unilateral contact variant of \myquote{sim\_contact3D.m}

\paragraph{\myquote{02\_beamFrictionFrequencySweep}} cantilevered Euler-Bernoulli beam subjected to dry friction, harmonically driven near resonance with the fundamental bending mode; comparison against Harmonic Balance results obtained using a dynamic Lagrangian approach for treating set-valued contact conditions; similar results are shown in \cite{Monjaraz.2021}; features a 1D frictional contact variant of \myquote{sim\_contact3D.m}

\paragraph{\myquote{03\_bladeCasingRubbing}} 3D FE model of a rotating compressor blade subjected to frictional impacts with a rigid oval casing; illustrates the use of an imposed gap and associated imposed gap velocity; similar results are shown in \cite{Monjaraz.2021}; please see requirements (\ssref{requirements}) for this particular example

\paragraph{\myquote{04\_obliqueContactStickSlipLiftoff}} 3D FE model of a cantilever subjected to oblique contact at its free end; the contact is preloaded and undergoes stick-slip-liftoff transitions under dynamic loading; illustrates how node-based quadrature of contact stress can be implemented; illustrates consistency and benefit of eliminating presumed sticking contacts from the projective equation system in \myquote{sim\_contact3D.m}; compares non-smooth Newton vs.~projected Jacobi method

\paragraph{\myquote{05\_squeakNoiseTestRig}} cantilevered beam with a curved plate at its free end, pressed against a flat plate, mimicking squeak noise generation \cite{Utzig.2021}; illustrates simulation with penalty regularized 3D contact
\\
\\
For details, please see header of respective example main file (script).

\subsection{Requirements\label{sec:requirements}}
The tool \NLstep relies on the classes \myquote{MechanicalSystem} and \myquote{CMS\_ROM}, which are part of \NLvib.
\NLvib is available via \url{https://github.com/maltekrack/NLvib} with a GNU license (GPL-3.0).
\NLvib is an academic \MATLAB tool for nonlinear vibration analysis, which features, among others, Harmonic Balance and numerical path continuation.
When running any of the included examples, the script \myquote{requireNLvib.m} in the \NLstep \myquote{SRC} folder is called, which checks if the required \NLvib functions/classes are on the \MATLAB search path.
If they are not, you are prompted an error how to fix this.
You can download \NLvib from the aforementioned github repository, and simply extract it in \NLstep's \myquote{SRC} folder.
When running any of the included examples, all sub-folders within \NLstep's \myquote{SRC} folder are added to the search path, which then includes also the required \NLvib functions/classes.
\\
To run the \myquote{03\_bladeCasingRubbing} example, you need to extract the three files contained in the uploaded \myquote{matrices.zip} archive into the \myquote{FEmodel} sub-folder.
Those files contain the mass matrix, the stiffness matrix, and the associated degree-of-freedom map.
To open the animation file generated when running the m-script, you need {\sf{CalculiX}}, which is an open source FE tool available at \url{https://www.dhondt.de/}.
To get an impression of this feature without having to download {\sf{CalculiX}}, an animated \myquote{gif} has been uploaded, too.
\\
\NLstep should work well with a wide range of \MATLAB releases, without the need for any toolbox.
There is currently one exception:
If you want to run \NLvib's \myquote{solve\_and\_continue.m}, as it is done in the example \myquote{02\_beamFrictionFrequencySweep} to compute the Harmonic Balance reference results, you need the optimization toolbox.

\section{Computational methodology\label{sec:comp}}
In this section, the computational methodology underlying the \NLstep tool is described.
The content is largely adopted from \cite{Monjaraz.2021}.
By reprising some of that content here, we aim to make this article self-contained.
Further, compared to \cite{Monjaraz.2021}, we revise the treatment of initially closed contacts, discuss the spatial integration of the contact stress in more detail, and introduce the idea to eliminate presumed sticking contacts.
\\
This section is organized as follows.
We define the structural dynamic FE model and the contact model in \ssrefs{FE} and \ssrefo{contact}, respectively.
In \sref{masslessCMS}, the reduced equation system is presented, which is obtained with the proposed component mode synthesis techniques, and yields singular partitions of the mass matrix associated with the contact boundary.
The semi-explicit time stepping scheme is described in \ssref{integration}.
Subsequently, the contact enforcement is addressed in \ssref{contactEnforcement}.
Finally, expected benefits and limitations are discussed in \ssref{benefitsLimitations}.

\subsection{Structural dynamic FE model\label{sec:FE}}
As problem setting, a system involving a single flexible body or multiple flexible bodies is considered.
The mechanics of this system is described using conventional finite elements.
No restriction is here imposed with respect to element types (solid vs.~shell vs.~beam; linear vs.~quadratic vs.~higher-order shape functions; spatial integration scheme).
To obtain mesh-independent results, a rather fine mesh is often needed, not only at the surface of the contact interface, but also in the region below.
A preceding nonlinear static FE analysis is in general carried out to obtain an equilibrium configuration.
Subsequently, small displacements are considered so that linear behavior can be assumed with the exception of contact.
With this, the governing equations of the structural dynamic FE model can be written in the form:
\ea{
\mm M_{\mrm{FE}}\,\mm a_{\mrm{FE}} + \mm D_{\mrm{FE}}\,\mm v_{\mrm{FE}} + \mm K\,\mm d_{\mrm{FE}} &=& \mm W\lam + \fexFE(t) \fp \label{eq:FE}
}
%
\eref{FE} describes the dynamic balance of inertia forces, viscous damping forces, elastic forces, contact forces, and imposed external forces.
Herein, $\mm d_{\mrm{FE}}$ is the vector of nodal displacements from the aforementioned equilibrium configuration, $\mm v_{\mrm{FE}} = \dot{\mm d}_{\mrm{FE}}$ and $\mm a_{\mrm{FE}} = \dot{\mm v}_{\mrm{FE}}$ are velocity and acceleration vector, respectively, where overdot ($\dot{\square}$) denotes derivative (of $\square$) with respect to time $t$.
Further, $\mm M_{\mrm{FE}}$, $\mm D_{\mrm{FE}}$ and $\mm K_{\mrm{FE}}$ are symmetric and positive definite mass, symmetric viscous damping, and symmetric and positive semi-definite stiffness matrices, respectively, and $\fexFE$ is the vector of imposed forces with known explicit time dependence.
Finally, $\lam$ is the vector of Lagrange multipliers which can be interpreted as three-dimensional contact forces, and the matrix $\mm W$ describes how the contact forces act on the FE model.

\subsection{Contact model\label{sec:contact}}
In this subsection, we mathematically formulate the contact constraints.
Consistent with the defined class of structural dynamic contact problems, small displacements are presumed.
This justifies simplifications of the contact model: no contact search needed, small sliding, node-to-surface formulation with node-based quadrature of contact stress appropriate \cite{Puso.2004}, coordinate transform to relative displacements at quadrature points feasible.
These simplifications are exploited in \NLstep.
That tool does not operate directly on a structural dynamic FE model, but instead on a reduced-order model, as derived in \ssref{masslessCMS}.
Still, we formulate the contact model on FE level here.
This way, we seek to obtain a complete description of the initial problem setting (involving an FE model with regular mass matrix).
This facilitates the comparison to the proposed simplified problem setting (involving a reduced-order model with singular mass matrix).
\\
As mentioned before, small sliding is assumed, which yields a constant matrix $\mm W$ in \eref{FE}.
The contact forces are obtained by \emph{spatial quadrature} of the contact stress, using a set of integration points with appropriate weights.
The \emph{contact laws} provide a relation between contact stress, gap and gap velocity.
The \emph{contact kinematics} relate the gap (and the gap velocity) at the integration points and the vector of nodal coordinates.
The contact kinematics, the contact laws and the quadrature of the contact stress, as considered in \NLstep, are explained in the following.
\\
Under the aforementioned small sliding assumption, the contact kinematics can be described by
\ea{
\g &=& \mm W^{\mrm T}\mm d_{\mrm{FE}} + \gimp(t)\fk\label{eq:cKinFE}\\
\gam &=& \mm W^{\mrm T}\mm v_{\mrm{FE}} + \gamimp(t)\fp \label{eq:cKinFEV}
}
Herein, $\g$ is the vector of relative displacements at the integration points,
and $\gimp$ is the imposed gap vector which may in general be non-zero and is allowed to have explicit time dependence.
The gap velocity is $\gam=\dot{\g}$, and the imposed gap velocity must satisfy $\gamimp(t) = \dgimp(t)$.
Recall that $\mm W$ is constant.
$\g$ is presumed to be sorted as $\g = \left[\g_1;\ldots;\g_{\nC}\right]$, where semicolon denotes vertical concatenation, $\nC$ is the total number of integration points, and $\g_j = \left[g_{\mrm{n},j};g_{\mrm{t}1,j};g_{\mrm{t}2,j}\right]$ contains the normal and the two orthogonal tangential components.
\\
$\lam$ are sorted analogous, and so is the contact stress vector $\mm p$.
As mentioned before, \NLstep permits a node-to-surface formulation, where the dependent nodes are used as integration points (\cf \ssref{typicalUsage}).
Let $A_j$ be the area associated with dependent node $j$ (integration point).
Then we have
\ea{
\lambda_{\mrm{n},j} &=& A_j p_{\mrm{n},j}\fk \label{eq:pn}\\
\mm{\lambda}_{\mrm{t},j} &=& A_j \mm{p}_{\mrm{t},j}\fk \label{eq:pt}
}
where $p_{\mrm{n},j}$ is the contact pressure, and $\mm p_{\mrm{t},j} = [p_{\mrm{t}1,j};p_{\mrm{t}2,j}]$ is the planar friction stress vector, each at integration point $j$, and $\lambda_{\mrm{n},j}$, $\mm{\lambda}_{\mrm{t},j}$ are the corresponding nodal forces.
\\
3D contact is modeled in terms of unilateral interaction in the normal contact direction, and dry Coulomb (spatial) friction in the tangential contact plane.
These conditions can be written in different, mathematically equivalent ways.
In this work, we write these as non-smooth equations
\ea{
p_{\mrm{n},j} - {\proj}_{\mathbb R_{0}^+}\left(p_{\mrm{n},j} - \varepsilon_{\mrm{n},j} \gamma_{\mrm{n},j}\right) &=& 0 \fk \label{eq:Signorini}\\
\mm p_{\mrm{t},j} - \proj_{\mathcal D\left(\mu_j \left(p_{\mrm{n},j}+p_{0,\mrm{n},j}\right)\right)}\left(\mm p_{\mrm{t},j} - \varepsilon_{\mrm{t},j} \mm\gamma_{\mrm{t},j} \right) &=& \mm 0\fk \label{eq:Coulomb} \\
\forall j \in \mathcal J\fk \quad \mathcal J &=& \lbrace j \vert g_{\mrm{n},j} \leq 0\rbrace \fp \label{eq:closedContacts}
}
\eref{Signorini} expresses the Signorini condition, where $\gamma_{\mrm{n},j}$ is the normal gap velocity at integration point $j$, while \eref{Coulomb} expresses the Coulomb law, where $\mm\gamma_{\mrm{t},j}$ the tangential gap velocity vector at integration point $j$.
$p_{0,\mrm{n},j}$ is the initial and $p_{\mrm{n},j}$ the dynamic part of the contact pressure, and $\mu_j$ is the local friction coefficient.
$\varepsilon_{\mrm{n},j}>0$, $\varepsilon_{\mrm{t},j}>0$ are positive real numbers.
The specific value of these numbers will become important in \ssref{contactEnforcement}.
Finally, $\projC{\mm x}$ denotes the projection of $\mm x$ onto the convex set $\mathcal C$, \ie, it returns the point in $\mathcal C$ that is closest to $\mm x$.
In particular, it returns $\mm x$ if $\mm x\in\mathcal C$.
As sets, we have $\mathbb R_0^+$, which is the set of non-negative real numbers, and $\mathcal D\left(r\right)$, which is the planar disk of radius $r$.
Note that the contact constraints are formulated on velocity level, and apply to the set of closed contacts, $\mathcal J$, \ie, those with a non-positive normal gap (\eref{closedContacts}), whereas open contacts remain unconstrained.
Note that the total contact pressure $p_{0,\mrm{n},j}+p_{\mrm{n},j}$ enters the contact law, but only the dynamic part $p_{\mrm{n},j}$ enters \eref{pn} and thus \eref{FE}.
This reflects that \eref{FE} describes the balance of dynamic forces, relative to the considered static equilibrium configuration.
\\
Writing the contact constraints as non-smooth equations, as in \erefs{Signorini}-\erefo{Coulomb}, can be interpreted as \emph{augmented Lagrangian} approach \cite{Alart.1991,Leine.2004}, and this is the point of departure for the robust contact enforcement algorithm described in \ssref{contactEnforcement}.
If unfamiliar with it, the projection-based notation may seem unnecessarily cryptic.
Thus, it seems useful to demonstrate that \erefs{Signorini} and \erefo{Coulomb} indeed imply the expected behavior.
Let's start with \eref{Signorini}.
First, it is useful to note that $\proj_{\mathbb R_0^+}(x)$ can simply be written as $\proj_{\mathbb R_0^+}(x)=\max(x,0)$.
For $p_{\mrm{n},j}=0$ (zero contact pressure), one obtains $\max\left(-\varepsilon_{\mrm{n},j}\gamma_{\mrm{n},j},0\right) = 0$, which correctly implies $\gamma_{\mrm{n},j}\geq 0$ (gap opens or remains closed).
For $\gamma_{\mrm{n},j}=0$ (gap remains closed), one obtains $p_{\mrm{n},j} = \max(p_{\mrm{n},j},0)$, which correctly implies $p_{\mrm{n},j}\geq 0$ (non-negative contact pressure).
Let's now turn to \eref{Coulomb}.
For $\mm\gamma_{\mrm{t},j}=\mm 0$ (sticking contact), one obtains $\mm p_{\mrm{t},j} = \proj_{\mathcal D}\left(\mm p_{\mrm{t},j}\right)$, which correctly implies that $\mm p_{\mrm{t},j} \in \mathcal D$ (the friction stress vector is in the Coulomb disk).
For a sliding contact, one can establish that $\mm p_{\mrm{t},j}$ is indeed at the boundary of the Coulomb disk, and that $\mm \gamma_{\mrm{t},j}$ may have arbitrary magnitude but strictly points in the direction opposing $\mm p_{\mrm{t},j}$.
\\
In the equilibrium configuration, obtained with the aforementioned static analysis step, each contact is either closed or open.
Initially closed contacts have a (non-negative) initial pressure $p_{0,\mrm{n},j}$.
Initially open contacts have a (non-negative) initial normal gap $g_{0,\mrm{n},j}$, where $\mm g_0$ is $\gimp$ evaluated at the start of the dynamic simulation.
For $\mm d_{\mrm{FE}}=\mm 0$, $\mm v_{\mrm{FE}} = \mm 0$, it follows from \erefs{cKinFE}-\erefo{Signorini} that $p_{0,\mrm{n},j}\geq 0$, $g_{0,\mrm{n},j}\geq 0$, and $g_{0,\mrm{n},j}~p_{0,\mrm{n},j}~=~0$; \ie, initial pressures and gaps must be non-negative, and non-zero pressure implies zero gap and vice versa.
In \NLstep, initially open contacts can have a (non-constant) imposed gap with explicit time dependence, $\gimp(t)$.
This includes the possibility of imposed relative displacements in the tangential contact directions.
Due to the small sliding restriction, this is mainly useful for modeling contact against a rigid obstacle that undergoes a prescribed (relative) motion, as opposed to flexible-flexible contact.
An example is a rotating aircraft engine blade that may come into contact with the casing (idealized as rigid obstacle), as in the included example \myquote{03\_bladeCasingRubbing}, \cf \ssref{includedExamples}.

\subsection{Massless-boundary component mode synthesis\label{sec:masslessCMS}}
In the dynamic case and for a positive definite mass matrix $\mm M_{\mrm{FE}}$, the initial problem described by \erefs{FE}-\erefo{closedContacts} is not well-posed.
If the mass matrix is modified in such a way that the partitions of the mass matrix associated with the contact boundary are zero (\emph{massless-boundary} model), one obtains a well-posed problem \cite{Doyen.2011b}.
In addition, it is much easier to devise a time integration and contact enforcement algorithm for this modified problem which provides high numerical robustness and accurate long-term behavior.
\\
We propose to apply a component mode synthesis method that readily yields a singular mass matrix, even for positive definite $\mm M_{\mrm{FE}}$.
This way, finite elements with standard shape functions and quadrature points can be used, and there is no need to directly modify the FE model.
Component mode synthesis is well-established in linear structural dynamics, especially in the context of sub-structuring \cite{Allen.2020}.
Here, it is useful for constructing so-called super-elements, \ie, reduced-order models approximating the behavior of certain sections, which can be readily used like ordinary finite elements.
The main idea is to approximate the FE nodal displacements in terms of a set of Ritz vectors (called component modes) and associated coefficients (generalized coordinates).
Substituting this into \eref{FE}, and requiring that the obtained residual is orthogonal to the component modes, yields a governing equation system for the generalized coordinates.
Specifically, two component mode synthesis methods are proposed, the modified Craig-Bampton method and the MacNeal method.
Those are described in \aref{CBMB} and \aref{MCN}.
\\
Regardless of whether one applies any of the aforementioned two component mode synthesis methods, or one redistributes the mass on FE level, one arrives at the equation system:
\ea{
\kbb \db + \kbi \di &=& \lam + \fexb(t) \fk \label{eq:b}\\
\mii \ai + \dii \vi + \kii \di + \kib \db &=& \fexi(t) \fk \label{eq:i}\\
\g &=&  \db + \gimp(t) \fk \label{eq:cKin}\\
\gam &=&  \vb + \gamimp(t) \fp \label{eq:cKinV}
}
\eref{b} is the static force balance at the boundary, whereas \eref{i} is the dynamic internal force balance.
Herein, $\db$ and $\di$ are the vectors of boundary and remaining (or internal) coordinates, respectively, and we have $\vi = \ddi$ and $\ai = \dvi$.
$\mii$, $\kii$, $\kib$, $\kbi$, are the respective partitions of the (reduced) mass and stiffness matrices.
\\
Recall from \ssref{typicalUsage} that a coordinate transform (with possible interpolation) is applied to obtain relative displacement coordinates at the dependent nodes of the contact interfaces.
Consequently, the matrix $\mm W$ does not appear anymore in \erefs{b}-\erefo{cKinV}, in contrast to the parent model in \erefs{FE}-\erefo{cKinFEV}.
\\
For 3D contact, the number of boundary coordinates, stacked in the vector $\db$, is $3\nC$, where $\nC$ is the total number of dependent nodes at the contact interfaces (which are used as integration points). 
The number of remaining coordinates, stacked in the vector $\di$, corresponds to the number of normal modes, $\nmod$, retained in the component mode synthesis.
An appropriate $\nmod$ depends on the problem, but it usually amounts to a few tens, say, 10 to 50.
For the two proposed component mode synthesis methods, $\mii$ is the identity matrix (\aref{CBMB}-\arefo{MCN}).
The partitions of the reduced stiffness matrix, $\kbi$ and $\kii$, on the other hand, are fully populated in general.
In the case of the modified Craig-Bampton method, $\kbb$ is diagonal, whereas it is full populated in the case of the MacNeal method.
\\
While the partitions of mass and stiffness matrices in \erefs{b}-\erefo{i} are obtained from the parent FE model, the damping matrix $\dii$ is typically defined in the reduced model.
If the damping aside from the explicitly modeled frictional contacts is deemed negligible, of course, $\dii=\mm 0$ is a valid choice.
Another particular choice is mass-proportional damping, $\dii = \alpha_{\mrm{D}} \mii$, which leads to a diagonal $\dii$ since $\mii$ is diagonal.
In the case of the modified Craig-Bampton method, $\mii$ is the identity matrix and $\kii = \operatorname{diag}\lbrace \omega_{\mrm{i},\ell}\rbrace$ (\aref{CBMB}).
Hence, one may specify the damping ratio $\Dmod_\ell$ per fixed-boundary normal mode via $\dii = \operatorname{diag}\lbrace 2\Dmod_\ell \omega_{\mrm{i},\ell}\rbrace$.
In practice, those values are based on experience / experimental observations.
In the case of the MacNeal method, $\kbb$ is generally fully populated.
A coordinate transform would thus be needed to specify modal damping ratios.
\\
MacNeal and modified Craig-Bampton method are expected to yield equivalent results for sufficiently high number of retained modes $\nmod$.
As the MacNeal method relies on free-interface normal modes, \ie, the modes obtained for unconstrained boundary, faster convergence with $\nmod$ is expected in scenarios with initially open contacts.
The opposite holds for the modified Craig-Bampton method:
This method relies on fixed-interface normal modes, \ie, the modes obtained for $\g=\mm 0$, and is expected to perform better in scenarios with initially closed (and sticking) contacts.
If both initially open and initially closed contacts are present in the same problem setting, a hybrid method might be interesting.

\subsection{Semi-explicit time stepping scheme\label{sec:integration}}
An \emph{event-capturing} approach is pursued, which is well-known for its ability to deal robustly with a large number of (opening-closing; sticking-sliding) events, including potential accumulation points, and 3D contact \cite{Acary.2013}. 
This is in contrast to an event-tracking/-driven approach that aims to directly compute the time instants of the events.
\\
For temporal quadrature, the \emph{leapfrog} scheme is used with a fixed time step.
This scheme has \emph{favorable energy conservation} properties and enjoys \emph{second-order accuracy} for fixed contact conditions.
An important aspect of the leapfrog scheme is that velocity and displacement grids are shifted by a half time step.
As detailed below, this permits the construction of an interesting semi-explicit method:
The internal force balance (\eref{i}) is stepped explicitly, while the static force balance at the boundary (\eref{b}) is solved enforcing the constraints in an implicit way.
\\
The leapfrog scheme is not widely used in structural dynamics, which is why a discussion of alternatives seems useful here.
First of all, a semi-explicit scheme is preferred over a fully explicit method, such as those in \cite{legr2012a,Chouly.2018}, aiming to treat the contact constraints more accurately.
With this, we seek to avoid the accumulation of errors over time, which is viewed as crucial for an accurate long-term simulation.
In structural dynamics, Newmark's quadrature rules in conjunction with equilibrium averaging are commonly used, which form the basis for, among others, the popular HHT- and generalized-$\alpha$ method.
Compared to the proposed semi-explicit scheme, this would generally lead to a fully-implicit scheme.
A potential benefit of this might be that larger time steps become feasible.
However, our experience shows that the proposed semi-explicit scheme converges already for time steps equal to or just slightly shorter than the maximum stable time step.
And this maximum stable time step is relatively large and mesh-independent, and its size can be easily estimated and controlled by the number of normal modes retained in the component mode synthesis.
Hence, we conjecture that a fully-implicit scheme might permit larger time steps, but would still require time steps similar to the semi-explicit scheme to achieve convergence.
For equal/similar time steps, a fully-implicit scheme, of course, leads to higher computational effort.
Besides the potential benefit of larger time steps, HHT- and generalized-$\alpha$ scheme are popular because they facilitate the introduction of numerical damping, especially of high-frequency modes.
However, by means of massless-boundary component mode synthesis, we aim specifically to make numerical damping unnecessary.
Finally, higher-order schemes are sometimes preferred.
We believe that this might indeed be beneficial in situations with long time spans without contact events, \ie, smooth motion where all contacts are open or sticking most of the time.
This could be explored as part of future research.
\\
The quadrature rules underlying the leapfrog scheme are
\ea{
\mm a^k &=& \frac{\mm v^{k+\frac12}-\mm v^{k-\frac12}}{\dt} \fk \label{eq:ak}\\
\mm v^k &=& \frac{\mm v^{k+\frac12}+\mm v^{k-\frac12}}{2} \fk \label{eq:vk}\\
\mm d^k &=& \mm d^{k-1}+\mm v^{k-\frac12}\dt \fp \label{eq:dk}
}
Herein, we used the abbreviation $\mm d^k=\mm d(t^k)$, $\mm v^{k+ \frac{1}{2}} = \mm v\left( t^k +  \frac{\Delta t}{2}\right)$, and so on, where $t^k$ is the $k$-th time level, and we use a fixed time step $\dt$; \ie, $t^k = t^{k-1}+\dt$.
\\
As described above, the key idea of the event-capturing time integration (or shortly: time stepping scheme) is, first, to explicitly step the linear internal dynamics, and second, to implicitly treat the quasi-static contact problem at the boundary.
Explicit step and implicit step are described in the following.
\\
For the \emph{explicit step}, \eref{i} is considered at time level $t^k$.
$\di^k$ and $\db^k$ are presumed given.
Restricting \erefs{ak}-\erefo{vk} to the internal coordinates, and substituting this into \eref{i}, one obtains
\ea{
\mii \frac{\vi^{k+\frac12}-\vi^{k-\frac12}}{\dt} + \dii \frac{\vi^{k+\frac12}+\vi^{k-\frac12}}{2} + \kii \di^k + \kib \db^k &=& \fexi(t^k) \fk \label{eq:itk}
}
\ea{
\vi^{k+\frac12} &=& \left(\frac{1}{\dt}\mii + \frac{1}{2}\dii\right)^{-1} \left(
\fexi(t^k)
+ \left(\frac{1}{\dt}\mii - \frac{1}{2}\dii\right)\vi^{k-\frac12}
- \kii \di^k
- \kib \db^k
\right)\fp \label{eq:vikponetwo}
}
Recall that $\mii$ is actually an identity matrix, and $\dii$ is either a diagonal matrix, or at least symmetric and positive definite (assuming positive damping of all modes).
Consequently, the matrix $\mii/\dt + \dii/2$ is symmetric and positive definite.
Thanks to the reduction of the internal dynamics to typically only a few tens of component modes, that matrix is relatively small.
And since it is time-constant, it is recommended to compute a factorization before starting the integration.
This way, the explicit step (\eref{vikponetwo}) is computationally cheap.
Once \eref{vikponetwo} has been evaluated, one uses \eref{dk}, restricted to the internal coordinates, to obtain $\di^{k+1}$,
\ea{
\di^{k+1} = \di^{k} + \vi^{k+\frac12} \dt\fp
\label{eq:dikp}
}
This completes the explicit step.
Due to the explicit character of this step, only conditional stability holds, even in the linear case.
The maximum stable time step is related to the highest retained modal frequency.
In practice, we observed stable long-term integration for
\ea{
\omega_{\mrm{max}}\dt \lesssim 1\fk\label{eq:dtmax}
}
where $\omega_{\mrm{max}} = \omega_{\mrm{s},\nmod}$ is computed for sticking contact, \ie, from the eigenvalue problem $\left(\kii - \omega_{\mrm{s},\ell}\mii\right)\mm\varphi_\ell = \mm 0$.
It is important to emphasize that the maximum stable time step does not decrease with mesh density; \ie, it is independent of the FE mesh.
\\
\\
For the \emph{implicit step}, \eref{b} is considered at time level $t^{k+1}$.
Recall that $\db^{k}$ is presumed given, and $\di^{k+1}$ is now additionally known from the explicit step.
Restricting \eref{dk} to the boundary coordinates, we obtain
\ea{
\db^{k+1} &=& \db^{k}+\vb^{k+\frac12}\dt\fp\label{eq:dbk}
}
Substituting this into \eref{b}, evaluated at $t^{k+1}$, one obtains
\ea{
\kbb\left(\db^{k}+\vb^{k+\frac12}\dt\right) + \kbi\di^{k+1} &=& \lam^{k+1} + \fexb(t^{k+1})\fk \\
\vb^{k+\frac12} &=& \frac{1}{\dt}\kbbinv\left(\lam^{k+1} + \fexb(t^{k+1}) - \kbi\di^{k+1}\right) - \frac{1}{\dt}\db^{k}\fp \label{eq:vbkmonetwo}
}
Substituting \eref{vbkmonetwo} into \eref{cKinV} evaluated at $t^{k+\frac12}$, one obtains
\ea{
\gam^{k+\frac12} &=& \vb^{k+\frac12} + \gamimp(t^{k+\frac12}) \fk\\
&=& \mm G\lam^{k+1} + \mm c \fk \label{eq:Glamc}\\
\mm G &=& \frac{1}{\dt}\kbbinv \fk \label{eq:G}\\
\mm c &=& \frac{1}{\dt}\kbbinv\left(\fexb(t^{k+1}) - \kbi\di^{k+1}\right) - \frac{1}{\dt}\db^{k} + \gamimp(t^{k+\frac12})\fp \label{eq:c}
}
Using an appropriate prediction of the gap $\mm g$, and the contact force $\lam$ at time level $t^k$, one estimates the set of closed contacts (\eref{closedContacts}).
Substituting \eref{Glamc} into \erefs{Signorini}-\erefo{Coulomb}, and taking into account the node-based quadrature of the contact stress (relating $\mm p$ and $\lam$), one obtains a non-smooth algebraic equation system for $\lam^{k+1}$.
The set estimation and the solution of the non-smooth algebraic equation system are described in \sref{contactEnforcement}.
Subsequently, one evaluates \erefs{Glamc}, \erefo{vbkmonetwo}, and \erefo{dbk}, to obtain $\gam^{k+\frac12}$, $\vb^{k+\frac12}$, and $\db^{k+1}$.
This completes the implicit step of the scheme.
The quasi-static character of the contact problem facilitates high numerical robustness and prevents artificial oscillations, without having to introduce algorithmic/numerical damping.

\subsection{Contact enforcement\label{sec:contactEnforcement}}
Contact enforcement is a challenging task, especially in context of dynamics \cite{Stewart.2006}.
Thanks to the singular mass matrix, the proposed method restricts the contact enforcement to a quasi-static sub-problem, \cf implicit step described in \ssref{integration}.
First, the set of closed contacts is estimated (\ssref{predict}).
Recall that the gap velocity of the closed contacts is to be constrained, whereas that of the open contacts should be unconstrained.
Optionally, second, the presumed sticking contacts are eliminated from the equation system (\ssref{eliminate}).
Third, the equation system is solved (\ssref{nonsmoothAE}).

\subsubsection{Prediction of open and sticking contacts\label{sec:predict}}
At the beginning of the implicit step, the gap, the gap velocity, and the contact force are predicted as
\ea{
\mm g^{\mrm{pre}} = \db^{k} + \vb^{k-\frac12}\dt + \gimp(t^{k+1})\fk \label{eq:gpre}\\
\mm \gamma^{\mrm{pre}} = \vb^{k-\frac12} + \gamimp(t^{k+1})\fk \label{eq:gampre}\\
\lam^{\mrm{pre}} = \lam^{k}\fp \label{eq:lampre}
}
Effectively, \eref{gpre} extrapolates the computed trajectory, assuming constant velocity, and the most recent available value of $\lam$ is simply adopted as prediction.
\\
Based on the predicted gap ($\mm g^{\mrm{pre}}$) and contact force ($\lam^{\mrm{pre}}$), the velocity-level constraints are activated.
It is useful to introduce sets of presumed open, $\mathcal O$, presumed sticking, $\mathcal S$, and remaining contacts, $\mathcal A$.
These are defined as follows:
\ea{
\mathcal O &=& \lbrace j \vert \lambda_{\mrm{n},j}^{\mrm{pre}} + \lambda_{0,\mrm{n},j} \leq 0 \land g_{\mrm{n},j}^{\mrm{pre}} >0 \rbrace\fk \label{eq:open}\\
\mathcal S &=& \lbrace j\notin\mathcal O \vert \sqrt{ \left(\lambda_{\mrm{t}1,j}^{\mrm{pre}}\right)^2 + \left(\lambda_{\mrm{t}2,j}^{\mrm{pre}}\right)^2 } < \mu \left(\lambda_{\mrm{n},j}^{\mrm{pre}} + \lambda_{0,\mrm{n},j}\right) \land \nonumber \\
&& \quad \sqrt{ \left(\gamma_{\mrm{t}1,j}^{\mrm{pre}}\right)^2 + \left(\gamma_{\mrm{t}2,j}^{\mrm{pre}}\right)^2 } < \mrm{tol}_{\gamma_{\mrm{t}}} \rbrace\fk \label{eq:sticking}\\
\mathcal A &=& \lbrace 1,\ldots,\nC\rbrace \backslash \left(\mathcal O \cup \mathcal S\right)\fp\label{eq:active}
}
To be treated as open, the prediction must indicate a positive normal gap and a non-positive normal force (\eref{open}).
To be treated as sticking, the prediction must indicate a tangential force vector within the open Coulomb disk and a negligible relative tangential velocity (\eref{sticking}).

\subsubsection{Elimination of presumed open and sticking contacts\label{sec:eliminate}}
It is useful to resort \eref{Glamc} as
\ea{
\vector{\mm\gamma_{\mathcal A} \\ \mm\gamma_{\mathcal O} \\ \mm\gamma_{\mathcal S} }
=
\matrix{ccc}{
\mm G_{\mathcal AA} & \mm G_{\mathcal AO} & \mm G_{\mathcal AS} \\
\mm G_{\mathcal OA} & \mm G_{\mathcal OO} & \mm G_{\mathcal OS} \\
\mm G_{\mathcal SA} & \mm G_{\mathcal SO} & \mm G_{\mathcal SS}
}
\vector{\mm\lambda_{\mathcal A} \\ \mm\lambda_{\mathcal O} \\ \mm\lambda_{\mathcal S} }
+
\vector{\mm c_{\mathcal A} \\ \mm c_{\mathcal O} \\ \mm c_{\mathcal S} }
\fp \label{eq:Glamplusc}
}
Presumed open contacts have zero total force, $\lambda_{\mrm{n},j}+\lambda_{0,\mrm{n},j} = 0$, for all $j\in\mathcal O$, so that $\mm\lambda_{\mathcal O}$ is known.
Further, presumed sticking contacts have zero gap velocity, $\mm\gamma_{\mathcal S} = \mm 0$.
Substituting this into \eref{Glamplusc}, one finds an expression for $\mm\gamma_{\mathcal A}$ as function of $\mm\lambda_{\mathcal A}$,
\ea{
\mm\gamma_{\mathcal A} &=& \mm G_{\mrm{red}}\mm\lambda_{\mathcal A} + {\mm c}_{\mrm{red}}\fk \label{eq:gamA}\\
{\mm G}_{\mrm{red}} &=& \mm G_{\mathcal AA} - \mm G_{\mathcal AS} \mm G_{\mathcal SS}^{-1} \mm G_{\mathcal SA}\fk \label{eq:Gred} \\
{\mm c}_{\mrm{red}} &=& \mm c_{\mathcal A} + \mm G_{\mathcal AO}\mm\lambda_{\mathcal O} - \mm G_{\mathcal AS} \mm G_{\mathcal SS}^{-1}\left(\mm c_{\mathcal S} + \mm G_{\mathcal SO}\mm\lambda_{\mathcal O}\right)\fp\label{eq:cred}
}
With this, the contact enforcement can be reduced to finding $\mm\lambda_{\mathcal A}$.
Note that $\mm\lambda_{\mathcal O}\neq \mm 0$ when initially closed contacts (with $\lambda_{0,\mrm{n},j}>0$) open up.
\\
The benefit of eliminating the presumed sticking contacts from the equation system is a smaller non-smooth algebraic equation system.
The drawback is that $\mm G_{\mrm{red}}$ must be recomputed each time the sets in \erefs{open}-\erefo{active} change.
And \eref{Gred} involves a Schur complement which may be expensive to compute if the number of presumed sticking contacts ($\mathcal S$) is large.
In some applications, the elimination of presumed sticking contacts may thus lead to higher computational effort.
Therefore, the elimination of presumed sticking contacts is implemented in \NLstep only as an option.
The elimination is deactivated on default, and it is switched on by setting the flag \myquote{Sopt.eliminatePresumedStickingContacts} to \true.
To prevent the elimination, formally, \eref{sticking} is simply replaced by $\mathcal S=\emptyset$.
It is important to emphasize that the elimination of the presumed open contacts is not optional.
Setting $\mathcal O = \emptyset$, we would erroneously constrain the relative velocity of open contacts.

\subsubsection{Solution of the non-smooth algebraic equation system\label{sec:nonsmoothAE}}
In \erefs{Glamplusc}-\erefo{cred}, contact forces ($\lam$) appear.
The contact constraints (\erefs{Signorini}-\erefo{Coulomb}), on the other hand, are formulated on stress level ($\mm p$).
Contact forces and stresses are related by spatial quadrature (\erefs{pn}-\erefo{pt}).
It is useful to write \erefs{Signorini}-\erefo{Coulomb} and \erefs{pn}-\erefo{pt} in a more compact way, restricted to all $j\in\mathcal A$:
\ea{
{\mm p}_{\mathcal A} - \projC{{\mm p}_{\mathcal A}-\epsAL\mm\gamma_{\mathcal A}} &=& \mm 0\fk \label{eq:paproj}\\
\mm\lambda_{\mathcal A} &=& \mm A \mm p_{\mathcal A}\fp \label{eq:lamAp}
}
Herein, ${\mm p}_{\mathcal A}$ vertically concatenates the 3D contact stress vectors, $[p_{\mrm{n},j};p_{\mrm{t}1,j};p_{\mrm{t}2,j}]$, for each $j\in\mathcal A$.
Further, $\mm A$ is a block diagonal matrix, the blocks of which are the diagonal matrices $A_j \mm I_{3\times 3}$, for each $j\in\mathcal A$, where $\mm I_{3\times 3}$ is the three-dimensional identity matrix.
Similarly, $\epsAL$ is a block diagonal matrix, the blocks of which are the diagonal matrices $\operatorname{diag}\lbrace \varepsilon_{\mrm{n},j}, \varepsilon_{\mrm{t},j}, \varepsilon_{\mrm{t},j}\rbrace$ for each $j\in\mathcal A$.
Within the global projection in \eref{paproj}, the set $\mathcal C$ is the Cartesian product of the sets $\mathcal C_j = \mathbb R_0^+\times \mathcal D\left(r_j\right)$, where $r_j = \mu_j \left(p_{\mrm{n},j}+p_{0,\mrm{n},j}\right)$, for each $j\in\mathcal A$.
\\
Substituting \eref{gamA} and \eref{lamAp} into \eref{paproj}, one obtains
\ea{
{\mm p}_{\mathcal A} - \projC{
{\mm p}_{\mathcal A}-\epsAL\left(
\mm G_{\mrm{red}}\mm A \mm p_{\mathcal A} + \mm c_{\mrm{red}}
\right)
} &=& \mm 0\fk \label{eq:paprojOne}
}
which is a non-smooth algebraic equation system for the vector of unknowns ${\mm p}_{\mathcal A}$.
Mathematical results on the convergence behavior of iterative solution methods are available mainly for symmetric matrices in front of $\mm p_{\mathcal A}$.
To recover symmetry, we use the following algebraic manipulation:
\ea{
{\mm p}_{\mathcal A} - \projC{
{\mm p}_{\mathcal A}-\epsAL\left(\mm A^{\mrm{T}}\right)^{-1}\,\left(
\mm A^{\mrm{T}}\mm G_{\mrm{red}}\mm A \mm p_{\mathcal A} + \mm A^{\mrm{T}}\mm c_{\mrm{red}}
\right)
} &=& \mm 0\fp \label{eq:paprojTwo}
}
Note that $\mm A$ is diagonal, so that its transpose, and the inverse of the transpose are also diagonal, and so is the product with $\epsAL$.
With the abbreviation $\mm x:= {\mm p}_{\mathcal A}$, \eref{paprojTwo} can be compactly written as
\ea{
\mm x - \projC{
\mm x - \epsALtil\left(
\tilde{\mm G} \mm x + \tilde{\mm c}
\right)
} &=& \mm 0\fk \label{eq:NSEQ}
}
with
\ea{
\epsALtil &=& \epsAL\left(\mm A^{\mrm{T}}\right)^{-1}\fk \label{eq:epsaltil}\\
\tilde{\mm G} &=& {\mm A^{\mrm T}\mm G_{\mrm{red}}\mm A}\fk \label{eq:Gtil}\\
\tilde{\mm c} &=& \mm A^{\mrm T}\mm c_{\mrm{red}}\fp
}
In \NLstep, two iterative solvers are implemented for the root-finding problem in \eref{NSEQ}, the projected Jacobi and the non-smooth Newton method.
These are described in the following two paragraphs, respectively.
Once a root, ${\mm p}_{\mathcal A}$, of \eref{NSEQ} has been found, \eref{lamAp} is used to evaluate the corresponding $\mm\lambda_{\mathcal A}$.
Subsequently, $\mm\lambda_{\mrm S}$ is obtained from \eref{Glamplusc}, using the aforementioned trivial solutions of $\mm\lambda_{\mathcal O}$ and $\mm\gamma_{\mathcal S}$.
\\
The \emph{projected Jacobi method} relies on the successive update formula
\ea{
\mm x^{(m+1)} = \projC{
\mm x^{(m)} - \epsALtil\left(
\tilde{\mm G} \mm x^{(m)} + \tilde{\mm c}
\right)
}\fp \label{eq:JORprox}
}
As initial guess, one uses $\mm x^{(0)}=\mm A^{-1}\mm\lambda^{\mrm{pre}}$.
The iteration is stopped when a relative error tolerance, or the specified maximum number of iterations is reached.
The residuum is measured in terms of the L-infinity norm of $\mm x^{(m+1)}-\mm x^{(m)}$, relative to the L-infinity norm of $\mm x^{(m)}$.
\\
The \emph{non-smooth Newton method} relies on the successive update formula
\ea{
\mm x^{(m+1)} &=& \mm x^{(m)} - \mm J^{-1}\,\mm r\left(\mm x^{(m)}\right)\fk \label{eq:newton}\\
\mm r(\mm x) &=& \mm x - \projC{
\mm x - \epsALtil\left(
\tilde{\mm G} \mm x + \tilde{\mm c}
\right)
}\fk \label{eq:res} \\
\mm J &=& \left.\frac{\mm r}{\mm x}\right|_{\mm x^{(m)}}\fp \label{eq:J}
}
Since $\projC{}$ is only absolutely continuous, the derivative in \eref{newton} is a generalized derivative in the sense of Clarke.
Initial guess and termination criteria are adopted from the projected Jacobi method.
\\
Compared to the projected Jacobi method, the non-smooth Newton method is expected to require much fewer iterations.
However, the computational cost per iteration is much higher in the non-smooth Newton method, since the generalized derivative matrix (\eref{J}) has to be evaluated and factorized.
This is in contrast to the simple update formula in \eref{JORprox}, whose evaluation is very fast, even for a large number of active contacts.
Note that the global projection ($\projC{}$) is broken down to projections for each active contact, which can be evaluated independently (permitting parallel computing).
Also, the projection involving the normal contact is independent of the tangential contact, but not vice versa.
It is useful to note that, consequently, the derivative of the global projection with respect to its argument is sparse.
However, $\mm J$ inherits the in general full population of $\tilde{\mm G}$ via the chain rule.
\\
Both the projected Jacobi and the non-smooth Newton method are known to converge well if $\tilde{\mm G}$ (called Delassus matrix \eg in \cite{Studer.2009}) is symmetric positive definite.
In accordance with \eref{Gtil}, $\tilde{\mm G}$ is symmetric positive definite, in the given case of positive quadrature weights $A_j>0$, if $\mm G_{\mrm{red}}$ is symmetric positive definite.
In accordance with \eref{Gred}, $\mm G_{\mrm{red}}$ is symmetric positive definite, in the given case of $\dt>0$, if $\kbbinv$ is symmetric positive definite.
For any reasonable mechanical system, $\kbb$ is symmetric positive definite, and so is its inverse.
An exception are mechanical systems with possible rigid-body motion (under fixed remaining coordinates, $\di=\mm 0$), which generally require special treatment.
\\
Under the above conditions, convergence of the iterative solvers is ensured for any set of positive numbers $\tilde{\varepsilon}_{\mrm{n},j}>0$, $\tilde{\varepsilon}_{\mrm{t},j}>0$.
Further, the solution of the non-smooth algebraic equation system is independent of the precise value of those numbers.
This is in complete contrast to constraint enforcement via regularization, where the solution depends on the penalty parameters.
However, to achieve \emph{fast} convergence, it is crucial to properly select $\tilde{\varepsilon}_{\mrm{n},j}$, $\tilde{\varepsilon}_{\mrm{t},j}$, which are called the augmented Lagrangian parameters.
In accordance with the proposition in Eqs.~4.59-4.60 in \cite{Studer.2009}, we use
\ea{
\tilde{\varepsilon}_{\mrm{n},j} &=& \frac{1}{\|\tilde{\mm G}_{\mrm{n},j}\|}\fk \label{eq:epsALn}\\
\tilde{\varepsilon}_{\mrm{t},j} &=& \frac{1}{\|\tilde{\mm G}_{\mrm{t},j}\|}\fk \label{eq:epsALt}\\
\|\tilde{\mm G}_{\mrm{n},j}\| &=& \begin{cases}
\left|\tilde{G}_{3j-2,3j-2}\right| & \tilde{\mm G}~\mrm{diagonal}~\mrm{dominant}\\
\sum\limits_{n=1}^{3\left|\mathcal A\right|} \left|\tilde{G}_{3j-2,n}\right| & \mrm{otherwise}
\end{cases}\fk \label{eq:Gnormn}\\
\|\tilde{\mm G}_{\mrm{t},j}\| &=& \begin{cases}
\frac12 \left|\tilde{G}_{3j-1,3j-1}\right| + \frac12 \left|\tilde{G}_{3j,3j}\right| & \tilde{\mm G}~\mrm{diagonal}~\mrm{dominant}\\
\frac12 \sum\limits_{n=1}^{3\left|\mathcal A\right|} \left|\tilde{G}_{3j-1,n}\right| + \left|\tilde{G}_{3j,n}\right| & \mrm{otherwise}
\end{cases}\fp \label{eq:Gnormt}
}
It is important to use the same $\tilde{\varepsilon}_{\mrm{t},j}$ for the two tangential components associated with the same contact.
Otherwise, the tangential gap velocity of sliding contacts would generally not point in the opposing direction of the friction stress (\cf~\eref{Coulomb}).

\subsection{Summary of the proposed algorithm for time step integration with contact enforcement\label{sec:algorithm}}
A summary of the proposed algorithm is given here.
Two options are available for the initial condition (IC).
The provided initial velocity $\mm v^{\mrm{init}}$ may either be interpreted as the velocity at time $t^0$; \ie, $\vi^0 = \mm v^{\mrm{init}}$.
Or it is interpreted as the velocity at time $t^{-\frac12}$.
The first option corresponds to time-collocated initial displacement and velocity.
The second option seems more natural in view of the shifted grid, and makes it easier to resume a simulation since the output velocity is also available on the shifted time grid.
\begin{algorithm}
\caption{Time-stepping scheme for dynamic contact problem}
\begin{algorithmic}[1]
\Require{time vector $t$, initial values $\mm d^{\mrm{init}}, \mm v^{\mrm{init}}$, mechanical system including contact element description}
\State \textbf{Initialization at} $k=0$
\State $\di^k = \di^{\mrm{init}}$
\State $\db^k = \db^{\mrm{init}}$
\If{IC aligned}
    \State $\vi^{k+\frac12}\leftarrow$ \eref{i} \Comment{Consider \eref{ak} with $\dt$ replaced by $\frac{\dt}{2}$.}
    \State $\vi^{k-\frac12}\leftarrow$ \eref{vk}
\ElsIf{IC shifted}
    \State $\vi^{k-\frac12}=\vi^{\mrm{init}}$
\EndIf
\State $\lam\leftarrow$ \eref{b} \Comment{Compute contact forces consistent with IC}

\\
\For{$k = 1=1,2,\ldots,n_t-1$}
    \State \textbf{Explicit Step:}
        \State $\vi^{k + \frac12} \leftarrow$ \eref{vikponetwo} 
        \State $\di^{k+1} \leftarrow$ \eref{dikp} 
    \State \textbf{Implicit Step:}
        \State $\mathcal A$  $\leftarrow$ \eref{active} \Comment{Predict active set.}
        \State (Optionally, eliminate presumed sticking contacts using \erefs{gamA}-\erefo{cred}.)
        \State $\lam_{\mathcal A}, \gam_{\mathcal A} \leftarrow$ \eref{paprojTwo} with \eref{lamAp} 
        \State $\vb^{k+\frac12} = \gam^{k+\frac12} - \gamimp(t^{k+\frac12})$ 
        \State $\db^{k+1}\leftarrow$ \eref{dbk} 
    \State Increment step: $k = k+1$

\EndFor

\end{algorithmic}
\end{algorithm}

\subsection{Expected benefits and known limitations\label{sec:benefitsLimitations}}
The loss of accuracy induced by the proposed component mode synthesis is deemed negligible in practice.
As shown in \arefo{CBMB}-\arefo{MCN}, the static compliance with respect to contact loads is preserved as precisely as in the parent FE model.
By selecting the retained normal modes, $\nmod$, or alternatively, the highest retained frequency $\omega_{\max}$, one adjusts the frequency band in which the dynamic compliance is accurately represented.
For sufficiently high $\nmod$ / $\omega_{\max}$, both vibration and wave propagation can be approximated with high fidelity \cite{Wu.1990,Tschigg.2018}.
As mentioned before, it is usually sufficient to retain a few tens of normal modes.
Finding an appropriate modal truncation is, in our experience, much simpler than ensuring FE mesh convergence.
The mesh must at least be fine enough to properly represent the (wave lengths of the) retained normal modes.
If the FE mesh is refined, it is generally not necessary to increase $\omega_{\max}$, and, therefore, the maximum stable time step (\eref{dtmax}) is mesh-independent.
This is viewed as an important benefit of the proposed reduced-order modeling via component mode synthesis.
A drawback of the effective compression is that the reduced stiffness matrix is in general fully populated, in contrast to that of the parent FE model.
\\
The FE mass redistribution method does not seem useful for problems involving shells / thin-walled structures, where a modification of the mass matrix might lead to relatively large errors.
With the proposed methods, the mass is not redistributed locally within the finite elements, but instead within the inertia associated with the component modes.
Consequently, it is not obvious to what extent the proposed component mode synthesis method is applicable to contact problems involving thin-walled structures.
\\
An important downside of the proposed method is its present restriction to linear behavior apart from contact. 
An extension to large rigid-body motion seems feasible via a floating frame of reference formulation \cite{shab1997}.
Further, component mode synthesis methods have been proposed to approximately model geometrically nonlinear deformation behavior \cite{Kuether.2015b,Delhez.2023}.
We view those extensions as interesting future work.
\\
With regard to the contact model, the proposed approach seems extendable towards large sliding (nonlinear contact kinematics).
Similarly, the node-to-surface formulation, which is still popular due to its simplicity and efficiency \cite{Galvez.2020}, could be replaced by a mortar formulation, in order to obtain more accurate contact stresses.
\\
An important benefit of the proposed algorithm is that there are practically \emph{no user parameters}.
In particular, thanks to the singular mass matrix, no impact law is needed to make the problem well-posed; \ie, no impact parameter such as a coefficient of restitution is to be specified.
Also, since the contact constraints are enforced without regularization, no penalty parameter is to be specified.
The augmented Lagrangian parameters do not affect the solution.
The specific setting of those parameters is given in \erefs{epsALn}-\erefo{Gnormt}, and, in our experience, this setting is almost always optimal in the sense that it minimizes the number of iterations.
As with any numerical solution algorithm, one should specify a (relative) tolerance, which we set slightly higher than machine precision, and a maximum number of iterations, which we set sufficiently large (\eg a few thousands).
In our experience so far, those default values never had to be adjusted to improve accuracy / performance.
As with any numerical time integration scheme, an appropriate time step $\dt$ has to be selected, where \eref{dtmax} provides a very good candidate value.
Besides the time step, the time integration scheme has no parameters.
In particular, there are no parameters that would introduce numerical damping.
This is viewed as important for accurate long-time behavior.
Thanks to the proposed component mode synthesis, the inertia associated with the (high-frequency) static modes is neglected, and hence there is no mass associated with the contact boundary.
Thus, no artificial high-frequency oscillations are expected.
Therefore, there should be no need for numerical damping from a theoretical perspective, and our experience so far supports this.

\section{Numerical examples\label{sec:numExamples}}
In this section, we illustrate the performance of the proposed computational method using two examples, namely the bouncing bar (\ssref{bouncingBar}) and a 3D model of a squeak noise test rig (\ssref{squeakNoiseTestRig}).
For reference, penalty regularization is combined either with the conventional mass-carrying or the proposed massless-boundary component mode synthesis approach.
More numerical examples are included in the public release of \NLstep, see \ssref{includedExamples}.

\subsection{Bouncing bar\label{sec:bouncingBar}}
The well-known bouncing bar benchmark problem was already described in \ssref{challenges}.
The benchmark is interesting, as an exact solution of the underlying spatially and temporally continuous problem is available (time-periodic bouncing).
Results obtained with the MacNeal and the modified Craig-Bampton method are shown in \fref{bouncingBarMCN} and \fref{bouncingBarCBMB}, respectively.
\fig[h!]{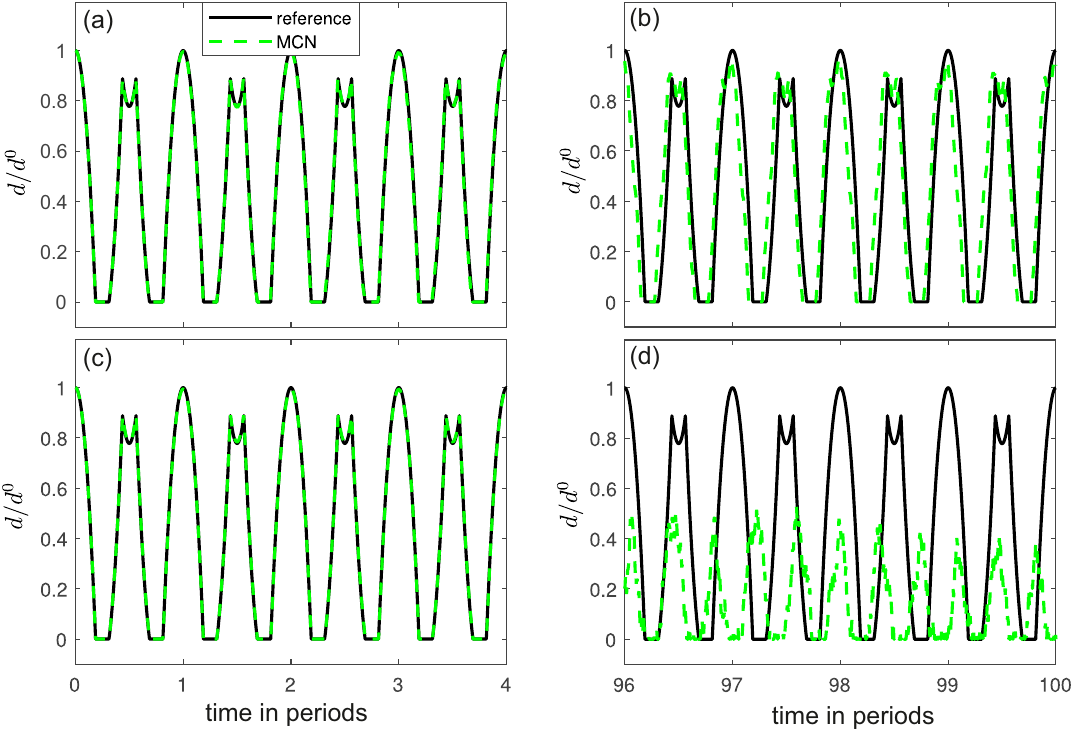}{Bouncing bar simulation results obtained with proposed algorithm using MacNeal's method (MCN) for component mode synthesis: (a)-(b) $\Delta t = 0.005~\mrm{s}$, $\nmod = 10$; (c)-(d) $\Delta t = 0.001~\mrm{s}$, $\nmod = 20$. The legend in (a) applies also to all sub-figures.}{1.0}
\fig[h!]{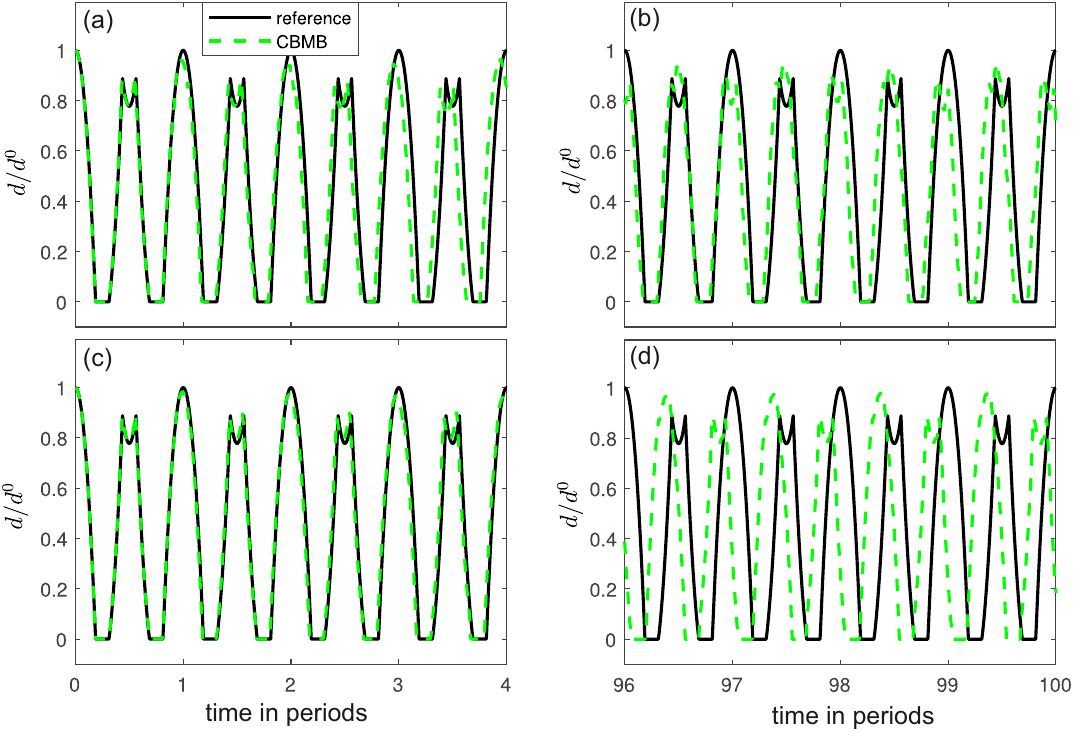}{Bouncing bar simulation results obtained with proposed algorithm using modified Craig-Bampton method (CBMB) for component mode synthesis: (a)-(b) $\Delta t = 0.005~\mrm{s}$, $\nmod = 10$; (c)-(d) $\Delta t = 0.001~\mrm{s}$, $\nmod = 20$. The legend in (a) applies also to all sub-figures.}{1.0}
\\
To put the results into perspective, it should be remarked that all numerical studies on the bouncing bar limit the shown time span, at most, to the initial four periods.
All computational methods proposed in the literature so far show large errors already in this initial time span, see \eg, the comprehensive overview in \cite{Doyen.2011}.
These errors take the form of substantial loss of energy and hence successively smaller bounces, and/or artificial oscillations of different magnitude, already on displacement level.
The results in \frefs{bouncingBarMCN}-\frefo{bouncingBarCBMB} reach a so far unprecedented accuracy in the time span of the initial four periods.
Also, the results show that periodic bouncing can be numerically reproduced even for 100 periods.
It should be remarked that the FE modeling already introduces a significant error.
The modal frequencies of the continuous bar are exact multiples of each other, leading to non-dispersive wave propagation within the continuum.
This is not the case anymore in the FE model.
As the massless-boundary component mode synthesis uses the FE model as point of departure, this error is propagated to the simulation results.
Higher accuracy could be achieved with a finer parent FE mesh.
This would lead to slightly higher computation effort in the pre-processing (component mode synthesis), while no significant effect on the actual simulation effort is expected.
In particular, such a mesh refinement would not imply a smaller time step.
\\
One can also infer that the MacNeal method yields higher accuracy in the initial four periods than the modified Craig-Bampton method.
Specifically, when using the modified Craig-Bampton method, the period length is slightly wrong; in accordance with the mass deficiency, it is actually shorter than the exact period.
The reason for this is that the MacNeal method relies on free-interface modes, whereas the modified Craig-Bampton method relies on fixed-interface modes.
As the interface (lower boundary) of the bar is free, \ie, not in contact with the rigid ground, initially and most of the time, faster convergence with the number of retained dynamic modes ($\nmod$) is achieved with a free-interface rather than a fixed-interface component mode synthesis method.
The accuracy of the modified Craig-Bampton method can be increased by retaining more dynamic modes, \eg 20 (\fref{bouncingBarCBMB}c-d) instead of 10 (\fref{bouncingBarCBMB}a-b).
This comes at the cost of a higher maximum frequency $\omega_{\mrm{max}}$ and, thus, a smaller time step is generally needed in accordance with \eref{dtmax}.
This supports our recommendation in \ssref{masslessCMS}, to use the MacNeal method for initially / predominantly open contact, and the modified Craig-Bampton method for initially / predominantly closed contact.
\\
One can also see that the MacNeal method may yield large errors when simulating very long time spans.
Counter-intuitively this happens here when reducing the time step, namely from $0.005~\mrm{s}$ to $0.001~\mrm{s}$.
We remark that we did not observe such behavior for any of the more application-oriented examples involving 3D contact we commonly simulate.
Interestingly, such behavior does not appear with the modified Craig-Bampton method.
For $\omega_{\max}\Delta t \lesssim 0.5$, stable long-term simulations were obtained, which were highly robust under further refinement of the time step.
\\
\\
In \fref{bouncingBarPenalty}, results obtained with the popular penalty regularization are shown.
For component mode synthesis, the Rubin method was used here.
This yields a positive definite mass matrix, \ie, mass-carrying boundary.
As the MacNeal method, the Rubin method is relies on free-interface modes, which is desired for the bouncing bar benchmark.
In all cases, 10 dynamic modes were retained, the time step was set to $0.001~\mrm{s}$, and it was ensured that the results do not change qualitatively upon further refinement of the time step.
By \emph{qualitatively}, we mean, in particular, beyond at what point large errors appear, or whether penetrations and artificial oscillations occur.
In contrast, high sensitivity with no clear convergence trend was observed with regard to the quantitative results.
Numerous time stepping schemes were applied, including the generalized-$\alpha$ method without and with numerical damping, and the schemes specifically developed for elasto-dynamic contact problems in \cite{Czekanski.2001,Czekanski.2001b}.
The depicted results were obtained with the dissipative scheme called CU-2 / New-2 in \cite{Czekanski.2001,Czekanski.2001b}.
All other tested scheme settings led to worse or at best equally erroneous results.
\fig[h!]{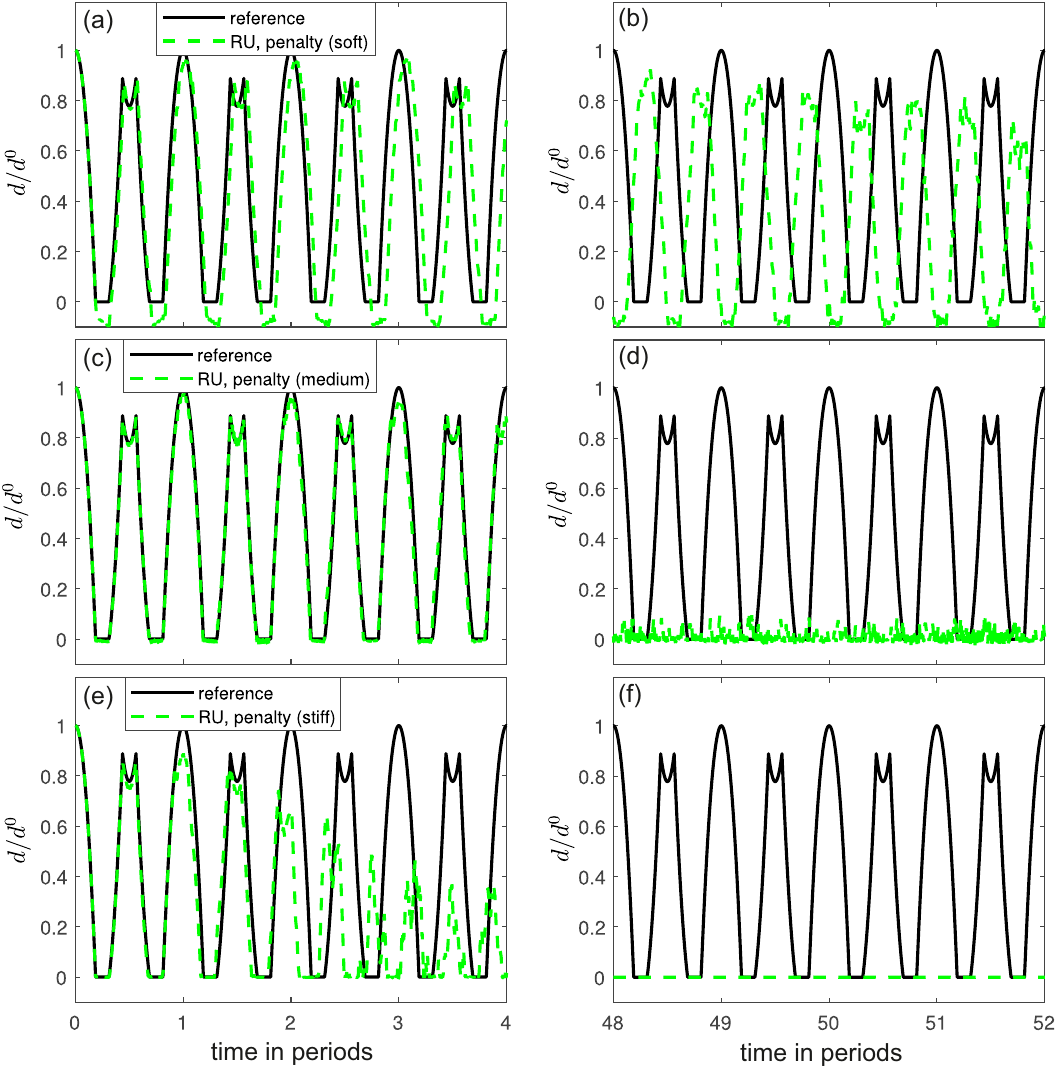}{Bouncing bar simulation results obtained with generalized-$\alpha$ scheme using Rubin's method for component mode synthesis and regularization with penalty stiffness $k_{\mrm{penalty}}$: (a)-(b) $k_{\mrm{penalty}}=10^3~\mrm{N}/\mrm{m}$; (c)-(d) $k_{\mrm{penalty}}=10^4~\mrm{N}/\mrm{m}$; $k_{\mrm{penalty}}=10^5~\mrm{N}/\mrm{m}$. In all cases $\nmod=10$, $\Delta t = 0.001~\mrm{s}$. The legend in the left column also applies to the right column.}{1.0}
\\
The only parameter varied within \fref{bouncingBarPenalty} is the steepness of the regularization, \ie, the penalty stiffness $k_{\mrm{penalty}}$.
For $k_{\mrm{penalty}}=10^3~\mrm{N}/\mrm{m}$, large penetrations are visible, and the recurrent bouncing stops at around 50 periods.
For $k_{\mrm{penalty}}=10^4~\mrm{N}/\mrm{m}$, the penetrations are still visible, artificial oscillations become apparent, and the recurrent bouncing stops already at around 3-4 periods.
For $k_{\mrm{penalty}}=10^5~\mrm{N}/\mrm{m}$, the penetration is not clearly visible, but the bouncing stops almost instantaneously.
Overall, it can thus be stated that the massless-boundary approach with penalty regularization yields much larger errors than the proposed massless-boundary approach without regularization.
Also, the results sensitively depend on the penalty stiffness, in complete contrast to the proposed non-regularized approach, where such a parameter is absent.
Further, only the proposed approach yields reasonably accurate simulation results in terms of the long-term dynamic behavior.

\subsection{Squeak noise test rig\label{sec:squeakNoiseTestRig}}
In this section, a 3D model of a cantilevered beam is considered, with a curved plate at its free end, pressed against a flat plate (\fref{NLstep_examples}e).
This is a model of a test rig designed to mimic squeak noise generation (recurrent stick-slip) \cite{Utzig.2021}.
The beam is subjected to a concentrated harmonic load with a frequency of $7~\mrm{Hz}$.
The vibration response is acquired at the beam's tip in vertical direction.
Fully three-dimensional frictional-unilateral contact is modeled with a friction coefficient of $0.36$.
The FE model was provided to us by authors of \cite{Utzig.2021}, but it is not publicly available.
Instead, the reduced-order model (ROM) is available in the released version of \NLstep.
As the contact is initially closed, and remains closed in the load range considered in this work, we use the modified Craig-Bampton method for component mode synthesis.
The ROM has five normal modes and six static constraint modes associated with the relative displacements at the 2 vertex nodes of two quadrilateral surface elements (linear shape functions) highlighted in \cite{Utzig.2021}, Fig. 4b.
Linear viscous dissipation is modeled with a damping ratio of $1\%$ specified for the retained five fixed-interface normal modes.
\\
Simulation results are shown in \fref{squeakNoiseTestRig}.
Besides the proposed leapfrog scheme in conjunction with a non-regularized contact enforcement, the popular generalized-$\alpha$ scheme was applied in conjunction with penalty regularization.
\fig[h!]{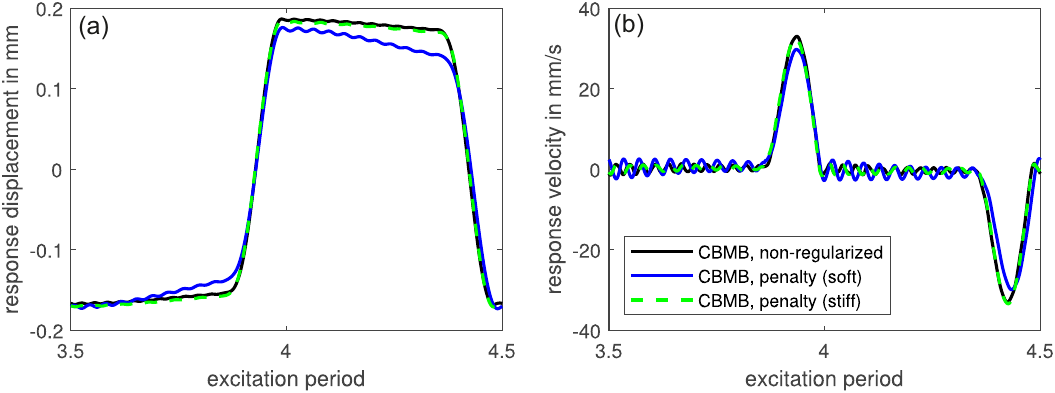}{Simulation results obtained for the model of the squeak noise test rig: (a) displacement, (b) velocity. The legend in (b) applies also to (a). CBMB: modified Craig-Bampton method.}{1.0}
\\
We remark here that the combination of a massless-boundary model with penalty regularization is not found in the literature yet, to the best of our knowledge.
As can be inferred from \fref{squeakNoiseTestRig}, reasonable results may be obtained with this combined approach.
Specifically, for increasing penalty stiffness, the results approach those of the non-regularized method.
We observed that a relatively high numerical damping must be specified to ensure numerical stability.
Overall, we recover the expected behavior for penalty regularization, namely
a high sensitivity of the results to the penalty parameter, and the need for relatively small time steps.
\\
The need for small time steps was further analyzed.
With the default (direct) Newton-Cholesky method, the \emph{maximum stable time step} was similar to the \emph{converged time step}, \ie, the time step beyond which a further refinement does not lead to a significant change of the results.
When replacing this direct method with a globalized Newton method, substantially larger time steps are feasible without loss of numerical stability.
However, this is not of practical use, since, first, the larger time steps lead to considerable error and, second, the computation effort per time step is larger.
With the proposed leapfrog scheme and non-regularized contact enforcement, the maximum stable time step is larger than in the case of the generalized-$\alpha$ scheme with a direct Newton solver.
The converged time step is similar.
Overall, the computation effort per time step is reduced.
Here, the projected Jacobi solver needed an average of just a few (ca.~2-3) iterations per time step.
\\
The computation effort for simulating five excitation periods, which is sufficient to reach a periodic steady state, is $<0.3~\mrm{s}$.
In \cite{Utzig.2021}, Harmonic Balance was used with a truncation order of 200, where it should be emphasized that only the lowest 86 harmonics were shown to have converged.
We estimate a computation effort (not reported in \cite{Utzig.2021}) in the range of minutes.
This corresponds to a speedup of ca.~three orders of magnitude thanks to the proposed approach.

\section{Conclusions and perspectives\label{sec:conclusions}}
The proposed computational approach offers several benefits for the class of structural dynamic contact problems.
The approach is compatible with standard FE tools, and it enables relatively large, mesh-independent time steps.
Further, the approach minimizes the number of user parameters.
In particular, neither a restitution coefficient / impact law, regularization/penalty parameters, nor numerical damping parameters are to be specified.
The numerical examples demonstrate high numerical efficiency and robustness.
The long-term dynamic behavior can be simulated accurately without indications of numerical/algorithmic dissipation.
For us surprisingly, the time stepping scheme outperforms Harmonic Balance in many cases, for the task to obtain the periodic steady-state vibration response.
The simulation of transients, and non-periodic steady-state behavior, or the analysis of basins of attraction of realistic industrial problems seems within reach.
\\
\NLstep or, more specifically, our implementations of the computational methods described in \sref{comp} that preceded the public release, have already been useful for several research projects, including experimental validation.
In \cite{Gehr.2022}, the simple scenario of a ball striking a beam was investigated for various boundary conditions and initial velocities.
Excellent agreement was found, both in terms of the rebound velocity of the ball and the energy distribution to high-frequency modes driven by wave propagation.
The test rig in \cite{MonjarazTec.2022} consisted of two cantilevered beams with a sample attached to each free end.
The sample surface was inclined, resulting in a frictional oblique impact.
Under harmonic excitation near the resonance with the first bending mode of the upper beam (natural frequency $10\%$ higher than that of the lower beam), the impacts lead to strongly modulated vibrations.
The agreement between the predictions and the measurements was very good.
Ongoing efforts go towards topography resolving contact simulations, where the proposed overall computational method is combined with an FE/BE multi-scale method \cite{Linder.2026}.
In the future, we plan to extend the approach towards geometrically nonlinear behavior and large rotations.

\section{Acknowledgements}
This work has been funded by the Deutsche Forschungsgemeinschaft (DFG, German Research Foundation) – project number 586900076.

\appendix

\section{User guide to \NLstep\label{sec:userGuide}}
\NLstep is available via \url{https://github.com/maltekrack/NLstep}.
In this appendix, key functionality and typical usage of \NLstep are explained.

\subsection{Key functionality\label{sec:keyFunctionality}}
Two important functions are contained in the \myquote{SRC} folder:

\paragraph{\myquote{sim\_contact3D.m}}
This function treats 3D frictional-unilateral contact in a non-regularized way (set-valued Coulomb-Signorini conditions).
The model of the mechanical system must have a massless boundary; \ie, the mass matrix must have singular partitions associated with the contact.
This is ensured by requiring that the model has been obtained by an appropriate component mode synthesis method implemented in the class \myquote{CMS\_ROM}.
The aforementioned leapfrog integration scheme is used, where the dynamic internal force balance is stepped in an explicit way, while the static force balance at the boundary is treated in an implicit way.
An event capturing strategy is pursued where the Coulomb-Signorini conditions are expressed via a non-smooth equation system, which is iteratively solved using a projected Jacobi  or a non-smooth Newton method.
The computational approach underlying this function is described in \sref{comp}.

\paragraph{\myquote{sim\_regularNL.m}}
This function is designed for regular nonlinear behavior.
The time stepping relies on Newmark's quadrature rules in conjunction with equilibrium averaging.
Popular particular forms include the HHT and the generalized-$\alpha$ method.
The algebraic equation system governing the coordinate vector at the next time level is solved using the Newton method with a Cholesky factorization of the analytical Jacobian.
\\
The main reason why the function \myquote{sim\_regularNL.m} is included in \NLstep is to show the poor numerical performance of standard time step integration methods in the case of sharply regularized contact laws.
Formally, this function is slightly more general than the function \myquote{sim\_contact3D.m} in the sense that it is not restricted to contact, but allows to treat quite arbitrary local nonlinear elements, and does not require a massless-boundary model (but it can deal with it).
The local nonlinear elements are defined as in \NLvib (\cite{NLvib2024}), but in contrast to the public \NLvib version, 3D penalty contact is implemented in this function.
\\
\\
We remark that the extension of \myquote{sim\_contact3D.m} by regular nonlinear elements, and both functions by global polynomial nonlinearity seems well-feasible.

\subsection{Typical usage\label{sec:typicalUsage}}
The typical usage of \NLstep entails the tasks:
\begin{enumerate}
    \item Set up a parent FE model and compute the reference configuration (static equilibrium).
    \item Prepare contact enforcement, and apply component mode synthesis.
    \item Define damping, forcing, and contact elements.
    \item Call the appropriate integrator (\ie time stepping scheme in combination with contact enforcement strategy).
    \item Carry out post-processing.
\end{enumerate}
This workflow is illustrated in the included examples, see \ssref{includedExamples}.
A few important details about some of the above tasks are explained in the following.
\\
\emph{Task 1}, to set up a parent FE model, can be carried out using a conventional (open source or commercial) FE tool.
The main requirement is that the FE tool permits the export of \emph{mass and stiffness matrices}, along with a \emph{degree-of-freedom map} that assigns a nodal translation/rotation degree of freedom to every row/column of these matrices.
By outsourcing the first task from \NLstep, we intend to achieve compatibility with established workflows involving, among others, preferred geometry representation using CAD/CAE tools, meshing tools, and custom material definitions.
\\
As explained before, the mass and stiffness matrices are generally obtained by a linear perturbation step around an equilibrium configuration.
This equilibrium configuration is generally obtained by a nonlinear static analysis step, where, among others, geometrically nonlinear and nonlinear contact behavior are accounted for, under various loads, including imposed displacements, imposed concentrated or distributed forces, thermal loads, and so on.
Both, nonlinear static analysis, and linear perturbation, are carried out with the aforementioned FE tool.
The aforementioned mass and stiffness matrices, to be exported from the FE tool, correspond to the setting with \emph{active linear constraints} (\eg, tied nodes/faces between sections and/or the ground), but with \emph{inactive contact constraints}.
In other words, the stiffness matrix must not contain the tangent stiffness contribution stemming from the contact forces, nor should any relative displacement at closed/sticking contacts be constrained in the exported model.
Further, the public \NLstep version cannot handle mixed formulations that are sometimes used for linear interface/tie constraints, where, in addition to displacement degrees of freedom, Lagrange multipliers are retained in the equation system.
Thus, in sub-structuring terminology, \emph{primal assembly} of components is presumed, so that linear constraints are imposed by eliminating degrees of freedom.
\\
To ensure a seamless modeling, consistent contact laws should be used; \ie, if the set-valued Coulomb-Signorini conditions are to be considered in \NLstep, those conditions (or a good approximation of them, \eg a sufficiently steep penalty regularization) should also be imposed in the static FE analysis step.
In general, contact can be enforced between FE interfaces and between an FE interface and the ground.
Consistent with the assumption of small displacements and rotations around the equilibrium configuration, \NLstep is restricted to \emph{small sliding}.
\NLstep permits a \emph{node-to-surface} contact formulation, relying on a node-based spatial quadrature of the contact stress.
To this end, one side of the contact interface is selected as dependent and the other as independent.
The (absolute) displacement degrees of freedom of the dependent nodes are replaced by relative displacement degrees of freedom.
The relative displacements must be sorted in triplets.
Each triplet starts with the relative displacement in the contact normal direction (increasing means opening contact), followed by the relative displacements in the two orthogonal tangential directions.
In general, thus, an appropriate coordinate transform must be applied to the parent FE model containing only absolute nodal degrees of freedom.
In addition, interpolation is necessary on the independent side to treat non-conforming meshes.
The (absolute) displacement degrees of freedom of the independent nodes are retained, along with all remaining coordinates.
The implementation of the described interpolation and coordinate transform are left to the user.
\NLstep evaluates the contact stress at each dependent node, and the consistent nodal force is obtained by multiplying this with the overall area associated to the respective node.
To obtain this overall area, one calculates the area per contact element face from the node positions,
and takes the sum over the areas of all faces that the node is connected to.
This is illustrated in the included example \myquote{04\_obliqueContactStickSlipLiftoff.m}.
At each integration point (dependent node), the normal gap or the contact pressure, as obtained after the static step, should be specified, depending on whether the point is initially open or initially closed, respectively.
This is done, during task 3, namely when the contact elements are defined.
Here, also the (local) friction coefficient, and the aforementioned overall area associated with each dependent node (quadrature weight for node-based numerical integration of contact stress) are provided.
\\
Within the code, task 1 is completed by creating an object of the class \myquote{MechanicalSystem}, or a derived class.
In the examples 01 (bar) and 02 (Euler-Bernoulli beam), the FE models are created within \MATLAB, using the classes \myquote{FE\_ElasticRod} and \myquote{FE\_EulerBernoulliBeam}, respectively.
In the examples 03 (blade) and 04 (3D beam), the 3D FE models are created with the open source FE tool {\sf{CalculiX}}.
The class \myquote{FEmodel} handles the output of this FE tool.
Specifically, it imports the mass and stiffness matrices, the aforementioned degree-of-freedom-map, as well as the node and element definitions.
Also, this class provides a method for animating displacement time series to illustrate simulation results.
If the user prefers another FE tool, it is recommended to derive a class from \myquote{MechanicalSystem} with similar functionality, possibly also with appropriate methods for preparing the contact enforcement and post-processing.
\\
\emph{Task 2} is completed by creating an object of the class \myquote{CMS\_ROM}.
Required inputs are a model, in the form of an object of the \myquote{MechanicalSystem} or a derived class (\eg \myquote{FEmodel}), and index vector of the boundary coordinates, an integer specifying the number of retained normal modes, and a string specifying the component mode synthesis method.
By \emph{boundary coordinates}, we mean the aforementioned relative displacements at the dependent nodes of the contact interfaces.
More specifically, the vector of degrees of freedom, evaluated at the provided index vector, must return a number of triplets, sorted as described above.
Different component mode synthesis methods are implemented in \myquote{CMS\_ROM}.
The standard Hurty-/Craig-Bampton method and the Rubin method are selected by string specifiers \myquote{CB} and \myquote{RU}, respectively.
These yield a positive definite mass matrix if the mass matrix of the parent FE model is positive definite (which is the case if conventional finite elements are used).
To obtain a massless-boundary model, the modified Craig-Bampton method, or the MacNeal method can be used (string specifier \myquote{CBMB} respectively \myquote{MCN}).
All four methods are described in \cite{Monjaraz.2021}; the modified Craig-Bampton and the MacNeal method are also described in \aref{CBMB} and \aref{MCN}, respectively.
\\
\emph{Task 3}, which involves the definition of damping, forcing, and contact elements is relatively straight-forward.
The syntax can probably be best learned from the included examples.
The specification of contact elements in terms of friction coefficient, initial normal gap / contact pressure, and area per dependent node was mentioned before.
Similarly, task 4 is relatively straight-forward.
For set-valued 3D contact, the function \myquote{sim\_contact3D.m} is to be called.
For penalty regularization, the function \myquote{sim\_regularNL.m} is to be called.
Besides the above defined object of the \myquote{CMS\_ROM} class, the initial values, and a time vector with equidistant time samples are to be provided. 
Upon successfully completed simulation, displacement, velocity, and nonlinear/contact forces are returned for each element of the time vector.
Also, solver information can be requested as optional output (number of iterations, norm of residuum, convergence/non-convergence exit flag of solver).
In addition, \myquote{sim\_contact3D.m} outputs contact states (open, sticking, sliding).
Further post-processing can be carried out (\emph{task 5}) in accordance with the user demands.

\section{Modified Craig-Bampton method\label{sec:CBMB}}
In this appendix, the modified Craig-Bampton method is described.
The conventional Craig-Bampton method is by far the most popular component mode synthesis method \cite{klerk2008}.
The proposed modification leads to zero partitions of the mass matrix associated with the contact, which is desired for structural dynamic contact problems, as explained in \ssref{masslessCMS}.
The point of departure are the matrices $\mm M$ and $\mm K$.
These are the mass and stiffness matrices of the initial FE model (\eref{FE}), only after the application of the coordinate transform described in \ssref{typicalUsage}.
Consequently, the partitioning is $\mm K = [\mm K_{\mrm{bb}} \mm K_{\mrm{bi}}; \mm K_{\mrm{ib}} \mm K_{\mrm{ii}}]$ and analogous for $\mm M$.
Formally, we can describe the coordinate transform as $\mm d_{\mrm{FE}} = \mm T \mm d$, so that we have $\mm M = \mm T^{\mrm{T}}\mm M_{\mrm{FE}}\mm T$, and analogous for $\mm K$.
\\
The modified Craig-Bampton method approximates $\mm d$ as
\ea{
\mm d &\simeq& \matrix{cc}{
\mm I & \mm 0 \\
\tilde{\mm\Psi} & \mm\Theta
}\vector{\db\\ \di}\fk
}
where $\db$, $\di$ are boundary coordinates and generalized remaining coordinates (\cf\erefs{b}-\erefo{i}).
Herein, $\mm I$ is the identity matrix, $\mm\Theta$ contains as columns the retained normal modes for fixed boundary, and $\tilde{\mm\Psi}$ contains an appropriate linear combination of $\mm\Theta$ and $\mm\Psi$, where the columns of $\mm\Psi$ represent the static displacement of the remaining degrees of freedom for unit displacement of the boundary coordinates.
More specifically, we retain the $\nmod$ lowest-frequency normal modes,
\ea{
\left(\mm K_{\mrm{ii}} - \omega_{\mrm{i},\ell}^2\mm M_{\mrm{ii}} \right)\mm\theta_{\ell} &=& \mm 0\fk \\
\mm{\theta}^{\mrm{T}}_\ell\mm M\mm{\theta}_\ell &=& 1\fk
}
where the modal angular frequencies are sorted as $\omega_{\mrm{i},1}\leq\ldots\leq\omega_{\mrm{i},\nmod}$, and the modal deflection shapes are normalized with respect to the mass matrix.
The computed modes are collected in the matrix $\mm\Theta = [\mm\theta_1 \cdots \mm\theta_{\nmod}]$.
$\mm\Psi$ is obtained as
\ea{
\mm\Psi &=& -\mm K\inv_{\mathrm{ii}}\mm K_{\mathrm{ib}}\fp\label{eq:Psi}
}
The partitions $\kbb$, $\kbi$ and $\kii$ of the reduced stiffness matrix (\erefs{b}-\erefo{i}) are obtained as:
\ea{
\kbb &=& \mm K_{\mrm{bb}} + \mm K_{\mrm{bi}}\tilde{\mm\Psi} + \tilde{\mm\Psi}^{\mrm{T}}\mm K_{\mrm{ib}} + \tilde{\mm\Psi}^{\mrm{T}}\mm K_{\mrm{ii}} \tilde{\mm\Psi}\fk\\
\kbi &=& \left(\mm K_{\mrm{bi}} + \tilde{\mm\Psi}^{\mrm{T}}\mm K_{\mrm{ii}}\right)\mm\Theta\fk\\
\kii &=& \operatorname{diag}\lbrace \omega_{\mrm{i},\ell}^2\rbrace\fk
}
where
\ea{
\mm\alpha &=& \mm\Theta^{\mrm T}\left( \mm M_{\mrm{ib}} + \mm M_{\mrm{ii}}\mm\Psi \right)\fk \\
\tilde{\mm\Psi} &=& \mm\Psi - \mm\Theta\mm\alpha\fp
}
The reduced mass matrix has the simple partitions
\ea{
\mm m_{\mrm{bb}} &=& \mm 0\label{eq:mbb}\fk\\
\mm m_{\mrm{bi}} &=& \mm 0 = \mm m_{\mrm{ib}}^{\mrm T} \fk\label{eq:mbi}\\
\mii &=& \mm I\fp\label{eq:mii}
}

\section{MacNeal method\label{sec:MCN}}
In this appendix, MacNeal's method of component mode synthesis \cite{macn1971} under consideration of rigid-body modes is described.
Since the stiffness matrix is only positive semi-definite and generally singular, the conventional definition of the static flexibility matrix as the inverse of the stiffness matrix cannot be applied.
Instead, the elastic flexibility must be defined by separating the rigid-body modes from the elastic modes.
This can be achieved using a generalized inverse or an inertia-relief formulation.
\\
The reduced basis consists of a subset of the free-interface normal modes and residual flexibility attachment modes, denoted by $\mm \Psi^{\mrm{ar}}$. The coordinate transformation is initially expressed in terms of boundary forces and generalized modal coordinates as
\ea{
\mm d_{\mrm{FE}} &\simeq&
\matrix{cc}{
\mm \Psi^{\mrm{ar}}_{\mrm b} & \mm \Phi_{\mrm b} \\
\mm \Psi^{\mrm{ar}}_{\mrm i} & \mm \Phi_{\mrm i}
}
\vector{\mm f_{\mrm b}\\ \di}
\label{eq:macneal}\fk
}
where $\mm f_{\mrm b}$ denotes the vector of boundary forces and $\di$ contains the generalized coordinates associated with the retained modes.
The subscripts $\mrm b$ and $\mrm i$ refer to boundary and internal degrees of freedom, respectively.
\\
The mass-normalized modal deflection shapes, $\mm\phi_\ell$, and their associated angular frequencies, $\omega_\ell$, are determined by solving the eigenvalue problem
\ea{
\left(\mm K - \omega_\ell^2\mm M \right)\mm\phi_\ell &=& \mm 0\fk\\
\mm\phi_\ell^{\mrm{T}}\mm M\mm\phi_\ell &=& 1 \fp
}
For a system with $s$ rigid-body modes, there are $s$ modal frequencies with value zero, $\omega_\ell^2=0$ and we can find $s$ linearly independent modes $\mm r_j$.
These are collected in the matrix
\ea{
\mm R = [\mm \phi_1,\ldots,\mm \phi_s]\fk
}
and satisfy
\ea{
\mm K\mm R=\mm 0\fp
}
The elastic (\ie non-rigid-body) modes have non-zero modal frequencies, $\omega_\ell^2\neq 0$.
The $\nmodEL = \nmod - s$ lowest-frequency elastic modes are retained and assembled as columns of
\ea{
\mm\Phi_{\mrm{ret}}=[\mm\phi_{s+1},\ldots,\mm\phi_{\nmod}]\fk
}
The corresponding diagonal matrix of squared angular frequencies is
\ea{
\mm\Omega^2_{\mrm{ret}}
=\operatorname{diag}(\omega_{s+1}^2,\ldots,\omega_{\nmod}^2)\fp
}
The elastic flexibility operator is defined using the complete set of elastic modes:
\ea{
\mm F_{\mathrm{el}}
=
\sum_{\ell\in\mathcal E}
\frac{\mm\phi_\ell\mm\phi_\ell^{\mrm{T}}}
{\omega_\ell^2}\fk
}
where $\mathcal E$ denotes the set of all elastic modes.
This operator maps self-equilibrated forces to elastic displacements, with the rigid-body contribution excluded.
Equivalently, it can be interpreted as a generalized inverse of the stiffness matrix on the elastic subspace.
\\
The attachment modes are obtained by applying unit forces to the boundary degrees of freedom.
Let
\ea{
\mm P_{\mrm b}=\vector{\mm I_{\mrm b}\\ \mm 0}
}
denote the corresponding force-selection matrix, such that the applied force vector is $\mm P_{\mrm b}\mm f_{\mrm b}$.
These boundary forces generally generate a nonzero resultant force and moment.
Therefore, they must be corrected to account for the rigid-body acceleration associated with inertia relief.
The corresponding rigid-body acceleration is
\ea{
\mm a_{\mrm R}
=\underbrace{(\mm R^{\mrm{T}}\mm M\mm R)^{-1}}_{\mm I}
\mm R^{\mrm{T}}\mm P_{\mrm b}\mm f_{\mrm b} = \mm R^{\mrm{T}} \mm P_{\mrm b}\mm f_{\mrm b}\fp
}
The inertia-relief-corrected force vector is then
\ea{
\mm f_{\mrm{IR}}
= \mm P_{\mrm b} \mm f_{\mrm b}
-\mm M\mm R\mm a_{\mrm R}  \mm P_{\mrm b} \mm f_{\mrm b}
 = \left( \mm I
-\mm M\mm R\mm R^{\mrm{T}} \right) \mm P_{\mrm b} \mm f_{\mrm b}\fp
}
By construction,
\ea{
\mm R^{\mrm{T}}\mm f_{\mathrm{IR}}=\mm 0.
}
Thus, the corrected load is self-equilibrated with respect to the rigid-body modes and produces an elastic deformation without introducing a spurious rigid-body contribution.
\\
The classical attachment modes are replaced by the inertia-relief attachment modes
\ea{
\mm\Psi^{\mrm a}
=\mm F_{\mathrm{el}}
\left[
\mm I
-\mm M\mm R\mm R^{\mrm{T}}
\right]\mm P_{\mrm b}\fp
}
These modes represent the elastic static response to the boundary forces after the associated rigid-body contribution has been removed.
\\
The retained elastic modes in the reduced order model already account for part of the elastic flexibility.
To avoid double-counting their contribution, the corresponding modal flexibility must be subtracted from the full elastic flexibility.
For mass-normalized eigenvectors, the modal flexibility associated with the retained modes is
\ea{
\mm F_{\mathrm{mod}}
=\mm\Phi_{\mrm{ret}}\Omega^{-2}_{\mrm{ret}}\mm\Phi^{\mrm{T}}_{\mrm{ret}}\fp
}
The residual flexibility operator is therefore defined as
\ea{
\mm F_{\mathrm{res}}
=\mm F_{\mathrm{el}}
-\mm F_{\mathrm{mod}}\fp
}
The residual flexibility attachment modes are obtained by applying this operator to the inertia-relief-corrected boundary loads:
\ea{
\mm\Psi^{\mrm{ar}}
=\mm F_{\mathrm{res}}
\left[
\mm I
-\mm M\mm R\mm R^{\mrm{T}}
\right]\mm P_{\mrm b}\fp
}
$\mm\Psi^{\mrm{ar}}$ is the first hyper-column of the matrix in \eref{macneal}.
Physically, it represents the static flexibility contribution of the neglected elastic modes, with the rigid-body contribution consistently excluded.
\\
To formulate the reduced model in terms of boundary displacements rather than boundary forces, we rewrite the coordinate transformation in \eref{macneal}.
From its boundary rows, we obtain
\ea{
\db
=\mm\Psi_{\mrm b}^{\mrm{ar}}\mm f_{\mrm b}+\mm\Phi_{\mrm b}\di\fp
}
Assuming that $\mm\Psi_{\mrm b}^{\mrm{ar}}$ is regular\footnote{For the selected boundary coordinates, it must be verified that $\mm\Psi_{\mrm b}^{\mrm{ar}}$ is regular.
If this matrix is singular or ill-conditioned, the boundary coordinates or the numerical treatment of the residual flexibility must be adjusted accordingly.}, the boundary forces can be expressed as
\ea{
\mm f_{\mrm b}
=(\mm\Psi_{\mrm b}^{\mrm{ar}})^{-1}
\left(\db-\mm\Phi_{\mrm b}\di\right)\fp
}
Substituting this expression into \eref{macneal} yields
\ea{
\mm d_{\mrm{FE}} &\simeq& \matrix{cc}{
\mm\Psi_{\mrm b}^{\mrm{ar}} & \mm\Phi_{\mrm b}\\
\mm\Psi_{\mrm i}^{\mrm{ar}} & \mm\Phi_{\mrm i}
}
\matrix{cc}{
(\mm\Psi_{\mrm b}^{\mrm{ar}})^{-1} & -(\mm\Psi_{\mrm b}^{\mrm{ar}})^{-1}\mm\Phi_{\mrm b} \\
\mm 0 & \mm I
}
\vector{\db \\ \di}\fp
\label{eq:macneal2}
}
Consequently, the displacement-based transformation can be written as
\ea{
\mm d_{\mrm{FE}}\simeq\mm T_{\mathrm{MN}}
\vector{\db \\ \di}\fk
}
with
\ea{
\mm T_{\mathrm{MN}}
=
\matrix{cc}{ \mm I_{\mrm b} & \mm 0 \\
\mm\Psi_{\mrm i}^{\mrm{ar}}(\mm\Psi_{\mrm b}^{\mrm{ar}})^{-1}
&
\mm\Phi_{\mrm i}-\mm\Psi_{\mrm i}^{\mrm{ar}}(\mm\Psi_{\mrm b}^{\mrm{ar}})^{-1}\mm\Phi_{\mrm b}
}\fp
}
This transformation explicitly retains the boundary displacements and the generalized modal coordinates, while accounting for the residual flexibility of the truncated elastic modes. We then obtain the partitions of the reduced stiffness matrix $\kbb$, $\kbi$, $\kii$ by projection
\ea{
\matrix{cc}{\kbb & \kbi \\ \kib & \kii} &=& \mm T_{\mathrm{MN}}^{\mrm T} \mm K \mm T_{\mathrm{MN}}\fp
}
The individual partitions of the reduced stiffness matrix can be derived explicitly, and simplified exploiting orthogonality relations. To this end, the displacement-based transformation matrix is partitioned column-wise as
\ea{
\mm T_{\mathrm{MN}}
&=&
\matrix{cc}{\mm T_{\mrm b} & \mm T_{\mrm i}}\fk
}
where $\mm T_{\mrm b}$ and $\mm T_{\mrm i}$ denote the columns associated with the retained boundary displacements and the generalized modal coordinates, respectively. These matrices are given by
\ea{
\mm T_{\mrm b}
&=&
\mm\Psi^{\mrm{ar}}
(\mm\Psi_{\mrm b}^{\mrm{ar}})^{-1}\fk\\
\mm T_{\mrm i}
&=&
\mm\Phi
-
\mm\Psi^{\mrm{ar}}
(\mm\Psi_{\mrm b}^{\mrm{ar}})^{-1}
\mm\Phi_{\mrm b}\fp
}
Considering the symmetry of the residual boundary flexibility matrix, $\mm\Psi_{\mrm b}^{\mrm{ar}})^{-\mrm T} = \mm\Psi_{\mrm b}^{\mrm{ar}})^{-1}$, the boundary-boundary partition can be expressed as
\ea{
\kbb
&=&
\mm T_{\mrm b}^{\mrm T}
\mm K
\mm T_{\mrm b}
\\
&=&
(\mm\Psi_{\mrm b}^{\mrm{ar}})^{-1}
\underbrace{
(\mm\Psi^{\mrm{ar}})^{\mrm T}
\mm K
\mm\Psi^{\mrm{ar}}
}_{=\mm\Psi_{\mrm b}^{\mrm{ar}}}
(\mm\Psi_{\mrm b}^{\mrm{ar}})^{-1}
\\
&=&
(\mm\Psi_{\mrm b}^{\mrm{ar}})^{-1}\fp
\label{eq:macneal_kbb}
}
Similarly, exploiting the stiffness orthogonality between
the retained normal modes and the residual flexibility
attachment modes, the boundary-internal partition is
obtained as
\ea{
\kbi
&=&
\mm T_{\mrm b}^{\mrm T}
\mm K
\mm T_{\mrm i}
\\
&=&
(\mm\Psi_{\mrm b}^{\mrm{ar}})^{-1}
(\mm\Psi^{\mrm{ar}})^{\mrm T}
\mm K
\left[
\mm\Phi
-
\mm\Psi^{\mrm{ar}}
(\mm\Psi_{\mrm b}^{\mrm{ar}})^{-1}
\mm\Phi_{\mrm b}
\right]
\\
&=&
(\mm\Psi_{\mrm b}^{\mrm{ar}})^{-1}
\underbrace{
(\mm\Psi^{\mrm{ar}})^{\mrm T}
\mm K\mm\Phi
}_{=\mm 0}
\\
&&-
(\mm\Psi_{\mrm b}^{\mrm{ar}})^{-1}
\underbrace{
(\mm\Psi^{\mrm{ar}})^{\mrm T}
\mm K\mm\Psi^{\mrm{ar}}
}_{=\mm\Psi_{\mrm b}^{\mrm{ar}}}
(\mm\Psi_{\mrm b}^{\mrm{ar}})^{-1}
\mm\Phi_{\mrm b}
\\
&=&
-(\mm\Psi_{\mrm b}^{\mrm{ar}})^{-1}
\mm\Phi_{\mrm b}\fp
\label{eq:macneal_kbi}
}
Finally, the internal-internal partition is obtained as
\ea{
\kii
&=&
\mm T_{\mrm i}^{\mrm T}
\mm K
\mm T_{\mrm i}
\\
&=&
\left[
\mm\Phi^{\mrm T}
-
\mm\Phi_{\mrm b}^{\mrm T}
(\mm\Psi_{\mrm b}^{\mrm{ar}})^{-1}
(\mm\Psi^{\mrm{ar}})^{\mrm T}
\right]
\mm K
\\
&&
\left[
\mm\Phi
-
\mm\Psi^{\mrm{ar}}
(\mm\Psi_{\mrm b}^{\mrm{ar}})^{-1}
\mm\Phi_{\mrm b}
\right]
\\
&=&
\underbrace{
\mm\Phi^{\mrm T}\mm K\mm\Phi
}_{=\mm\Omega^2}
\\
&&-
\underbrace{
\mm\Phi^{\mrm T}
\mm K\mm\Psi^{\mrm{ar}}
}_{=\mm 0}
(\mm\Psi_{\mrm b}^{\mrm{ar}})^{-1}
\mm\Phi_{\mrm b}
\\
&&-
\mm\Phi_{\mrm b}^{\mrm T}
(\mm\Psi_{\mrm b}^{\mrm{ar}})^{-1}
\underbrace{
(\mm\Psi^{\mrm{ar}})^{\mrm T}
\mm K\mm\Phi
}_{=\mm 0}
\\
&&+
\mm\Phi_{\mrm b}^{\mrm T}
(\mm\Psi_{\mrm b}^{\mrm{ar}})^{-1}
\underbrace{
(\mm\Psi^{\mrm{ar}})^{\mrm T}
\mm K\mm\Psi^{\mrm{ar}}
}_{=\mm\Psi_{\mrm b}^{\mrm{ar}}}
(\mm\Psi_{\mrm b}^{\mrm{ar}})^{-1}
\mm\Phi_{\mrm b}
\\
&=&
\mm\Omega^2
+
\mm\Phi_{\mrm b}^{\mrm T}
(\mm\Psi_{\mrm b}^{\mrm{ar}})^{-1}
\mm\Phi_{\mrm b}\fp
\label{eq:macneal_kii}
}
Note that $\mm\Phi = \matrix{cc}{\mm R & \mm\Phi_{\mrm{ret}}}$ is the second hyper-column of the matrix in \eref{macneal}.
\\
Collecting the individual partitions, the reduced stiffness
matrix of the MacNeal method can be expressed explicitly as
\ea{
\matrix{cc}{
\kbb & \kbi\\
\kib & \kii
}
&=&
\matrix{cc}{
(\mm\Psi_{\mrm b}^{\mrm{ar}})^{-1}
&
-(\mm\Psi_{\mrm b}^{\mrm{ar}})^{-1}
\mm\Phi_{\mrm b}\\
-\mm\Phi_{\mrm b}^{\mrm T}
(\mm\Psi_{\mrm b}^{\mrm{ar}})^{-1}
&
\mm\Omega^2
+
\mm\Phi_{\mrm b}^{\mrm T}
(\mm\Psi_{\mrm b}^{\mrm{ar}})^{-1}
\mm\Phi_{\mrm b}
}\fp
\label{eq:macneal_stiffness}
}
\\
Notably for the MacNeal method, this transformation matrix is only applied to reduce the stiffness matrix, while the mass matrix is as in \erefs{mbb}-\erefo{mii}.

\end{document}